%% file: main.tex
\pdfoutput=1
\documentclass[11pt]{article}
\usepackage[T1]{fontenc}
\usepackage{lmodern}
\usepackage{smile}
\usepackage{fullpage}
\usepackage[protrusion=true,expansion=true]{microtype}
\usepackage[dvipsnames]{xcolor}
\usepackage[colorlinks,linkcolor=BrickRed,citecolor=NavyBlue,urlcolor=NavyBlue]{hyperref}
\usepackage{tabularx}
\usepackage{enumitem}
\usepackage{setspace}
\usepackage{caption}
\usepackage{placeins}
\usepackage{flafter}
\usepackage{xurl}
\setlist{nosep,leftmargin=*}
\graphicspath{{figures/}}
\setcitestyle{authoryear,round}

\providecommand{\yb}{\mathbf{y}}
\providecommand{\zb}{\mathbf{z}}
\providecommand{\xb}{\mathbf{x}}
\providecommand{\RR}{\mathbb{R}}
\providecommand{\EE}{\mathbb{E}}
\providecommand{\PP}{\mathbb{P}}
\providecommand{\bmu}{\boldsymbol{\mu}}
\providecommand{\bgamma}{\boldsymbol{\gamma}}
\providecommand{\bbeta}{\boldsymbol{\beta}}
\providecommand{\bLambda}{\boldsymbol{\Lambda}}
\providecommand{\bSigma}{\boldsymbol{\Sigma}}

\providecommand{\bsigma}{\boldsymbol{\sigma}}
\providecommand{\Rb}{\mathbf{R}}
\providecommand{\Db}{\mathbf{D}}
\newcommand{\USG}{\text{USG\%}}
\newcommand{\TSP}{\text{TS\%}}

\title{Posterior Computation over Mixture Structures for Two-Tier Bayesian Copula Models of Player Roles}
\author{
  Yue Yu\thanks{Department of Statistics, Indiana University; email: {\tt yyu3@iu.edu}}
  \and
  Hou-Cheng Yang\thanks{Department of Statistics, Florida State University; email: {\tt hy15e@my.fsu.edu}}
  \and
  Yujian Liu\thanks{School of Economics and Management, Shanghai University of Sport; email: {\tt liuyujian02@sus.edu.cn}}
  \and
  Guanyu Hu\thanks{Department of Statistics and Probability, Michigan State University; email: {\tt huguanyu@msu.edu}}
}
\date{}

\begin{document}
\maketitle

\begin{abstract}
\input{sections/00_abstract}
\end{abstract}


\input{sections/01_introduction}
\input{sections/02_model}
\input{sections/03_computation}
\input{sections/04_dependence}
\input{sections/05_study}
\input{sections/06_scouting}
\input{sections/07_conclusion}

\bibliographystyle{plainnat}
\bibliography{reference}

\newpage
\appendix
\let\appendixsection\section
\renewcommand{\section}{\FloatBarrier\appendixsection}   
\begin{center}
{\Large\bfseries Appendix}
\end{center}
\input{sections/A_appendix}
\input{sections/B_estimation}
\input{sections/H_proofs}
\input{sections/G_dependence}
\input{sections/C_simulation}
\input{sections/D_comparison}
\input{sections/EC_comparison}
\input{sections/E_additional}
\input{sections/F_playmakers}
\input{sections/I_career}

\end{document}

%% file: sections/00_abstract.tex
Basketball analysts increasingly group players into roles inferred from
statistics rather than listed positions. Existing clusterings let size and
career stage shape these roles: a seven-footer's rebounding or a rookie's
inefficiency can define one. We propose a two-tier Bayesian mixture that
separates size and career stage from roles. A player-season enters a branch
with probabilities depending on height and weight, then a role with
probabilities depending on career stage. A copula is essential to what a role
means: the statistics have skewed, bounded margins that shift with size and
career stage, while playing style lies in their dependence, including
trade-offs such as three-point shooting against drawing fouls. A Gaussian copula models this
dependence separately from the margins, and each branch has a prior on its
number of roles. Computation is the main obstacle; our first contribution is
three algorithms that make the posterior tractable. A mode search that
restarts from every grouping of roles into branches escapes the local optima
of 128 $k$-means starts. To choose the number of roles, we compute marginal
likelihoods by bridge sampling, correcting for the prior's constant and label
switching, with a rule for which runs to trust. Certified Hermite series
exactly recover the dependence a fitted copula implies on the reported scale.
In simulations, the posterior recovers the true structure. Our second
contribution is the application: on 1{,}474 NBA player-seasons, the posterior
concentrates on six roles in three branches. The model predicts the held-out
2025--26 season better than listed positions, nine published clusterings and a
latent process mixture, which cannot represent negative dependence. For
scouting and player development, we match each young player with similar
veterans, whose roles forecast his later role better than his current one. Our
algorithms apply to any mixture with grouped components and any Gaussian
copula with given margins.

%% file: sections/01_introduction.tex
\section{Introduction}\label{sec:intro}

In 2021--22 the NBA's leader in assists per game among rotation players (at least 20 games and 500 minutes) was Chris Paul, a six-foot point guard in his seventeenth season. Four seasons later the leader was Nikola Joki\'c, a 6-foot-11 center. Call the top 15\% of each season's rotation players by assist rate its playmakers. Between 2011--16 and 2021--26 their height gap to the league average halved, and their pass-first share (at least 0.45 assists per point) fell from 44\% to 30\%. So where did the pass-first point guard go? Listed positions cannot tell, since Joki\'c is a center while Gilgeous-Alexander and Don\v{c}i\'c, other high-usage playmakers, are listed as point guards.

Answering such questions means clustering players into roles: what a player does on the floor, compared with players who did it before him. Across the management sciences, mixture models are the standard statistical tool for such grouping problems, most prominently in market segmentation and customer heterogeneity \citep{punj1983cluster, wedel1995mixture, allenby1998marketing, wedel2000market, rossi2005bayesian}. A Bayesian mixture gives role probabilities and, in principle, a posterior over model structures, provided that posterior can be computed. Computation is the bottleneck when the mixture weights, the number of components and the dependence structure are all unknown. This paper develops that computation and applies it to NBA roles.

Model-based clustering is well developed in statistics \citep{fraley2002model, mclachlan2000finite}, and basketball analysts have replaced positions with statistical clusters. Most studies use $k$-means or its fuzzy variant \citep{piette2010scoring, gong2024estimating, penner2025player, south2025basketball}, Gaussian mixtures \citep{lutz2012cluster, kalman2020lineup} and classes of height, weight and experience \citep{zhang2018clustering}. Others group players by their shooting with Bayesian mixtures \citep{hu2021bayesian, wong2022joint, hu2023zero}. Closest to ours, \citet{liu2026dirichlet} fitted a Dirichlet-process mixture of $t$ copulas with gamma margins to twelve advanced statistics and age. These taxonomies cluster statistics that partly reflect a player's size and career stage, absorbing a seven-footer's rebounding and a rookie's inefficiency into the roles.

To separate size and career stage from roles, we propose a two-tier Bayesian mixture whose weights depend on covariates \citep{jacobs1991adaptive, jordan1994hierarchical, gormley2019moe}. A player-season's prior branch probability depends on size, and its role probability within that branch depends on starter share, contract status and experience. Both sets of covariates also shift the expected statistics. What a role means then rests on the joint distribution of its statistics, and three features of player data rule out standard choices. First, percentages, per-minute rates and counts have skewed or bounded margins on different scales, so a Gaussian component confuses marginal shape with dependence. Second, size and career stage shift the margins, and those shifts must not distort the dependence defining a playing style. Third, dependence is not all positive: within a role, players who take more three-point shots draw fewer free throws and block fewer shots, which models with nonnegative dependence miss. A Gaussian copula separates non-Gaussian margins shifting with size, career stage and minutes from a correlation matrix that captures both positive and negative within-role dependence. Twelve box-score and advanced statistics follow this copula within each role, and a second stage examines departures from it with vine copulas \citep{aas2009pair}. Each branch's number of roles has a prior, as in mixtures of finite mixtures \citep{miller2018mixture, fruhwirth2021generalized}.

Our model relates to two other lines of work, and the contrast shows why we need the copula. The first is latent class clustering of multiple outcomes, as fitted by the R package \texttt{lcmm} \citep{proustlima2017estimation}. These models either treat the statistics as independent within a class, discarding the dependence defining a playing style, or induce dependence via one latent variable, making it nonnegative and of rank one (Section~\ref{sec:latent}). A copula mixture instead estimates unrestricted dependence within each role. The second is the NORTA method, which uses a Gaussian copula to generate random vectors with given margins and correlations \citep{cario1996autoregressive, chen2001initialization}. Here we estimate the copula rather than simulate from it, with parametric margins as in Gaussian copula regression \citep{pitt2006efficient} instead of rank-based semiparametric margins \citep{hoff2007extending, liu2009nonparanormal}. Estimation raises a problem absent in simulation: the dependence a fitted copula implies among the reported statistics and season counts differs from its correlation matrix and has no closed form on those scales (Section~\ref{sec:scales}).

Our first contribution is computational: three algorithms for problems that arise across Bayesian mixture modeling (Section~\ref{sec:inference}). First, the likelihood surface has many local modes, a long-recognized obstacle to EM-based mixture fitting \citep{dempster1977maximum, biernacki2003choosing}. A mode search restarting from every grouping of roles into branches escapes the local optima of $k$-means starts (Algorithm~\ref{alg:mode}). Second, the posterior over structures requires each structure's marginal likelihood, a classical problem in Bayesian computation \citep{gelfand1994bayesian, chib1995marginal, chib2001marginal}. We combine the prior's normalizing constant, the masses of each mode's relabeled copies \citep{stephens2000dealing, jasra2005markov} and bridge sampling \citep{meng1996simulating} in its warp-III form \citep{meng2002warp} with a rule for which runs to trust (Algorithm~\ref{alg:marginal}). Third, certified Hermite series give the exact dependence on the scales of the reported statistics and season counts, with truncation errors below $10^{-12}$ (Proposition~\ref{prop:exact}). Propositions in Section~\ref{sec:exact} also show what latent class and latent process models cannot represent. In simulations, the posterior recovers the true structure and each component matters where the data have the feature it models; the published clusterings and a latent process mixture fit worse out of sample (Section~\ref{sec:costs}).

Our second contribution is the application, with role cards, veteran comparables and scouting projections. On 1{,}474 player-seasons, the posterior over structures and WAIC both choose six roles in three branches (Section~\ref{sec:study}). The roles are perimeter scorers and connectors among the guards; floor spacers on the wings; and rim protectors, skilled bigs and a small role of star creators among the tallest players (Section~\ref{sec:roles}). The model describes a held-out season better than listed positions, nine published clusterings refitted to our statistics and a latent process mixture (Section~\ref{sec:comparison}). Scouting reports matching young players with veterans of earlier classes forecast a player's later role better than his current role does (Section~\ref{sec:scouting}). Finally, the roles answer our opening question: four in five of today's pass-first seasons belong to the connectors. Across 2011--16 and 2021--26 pass-first seasons stayed with the guards, while the creators' share of each season's ten assist leaders rose from 4\% to 26\% (Section~\ref{sec:playmakers}).

%% file: sections/02_model.tex
\section{A Two-Tier Copula Mixture of Player Roles}\label{sec:model}

\begin{figure}[tbp]
\centering
\includegraphics[width=0.84\textwidth]{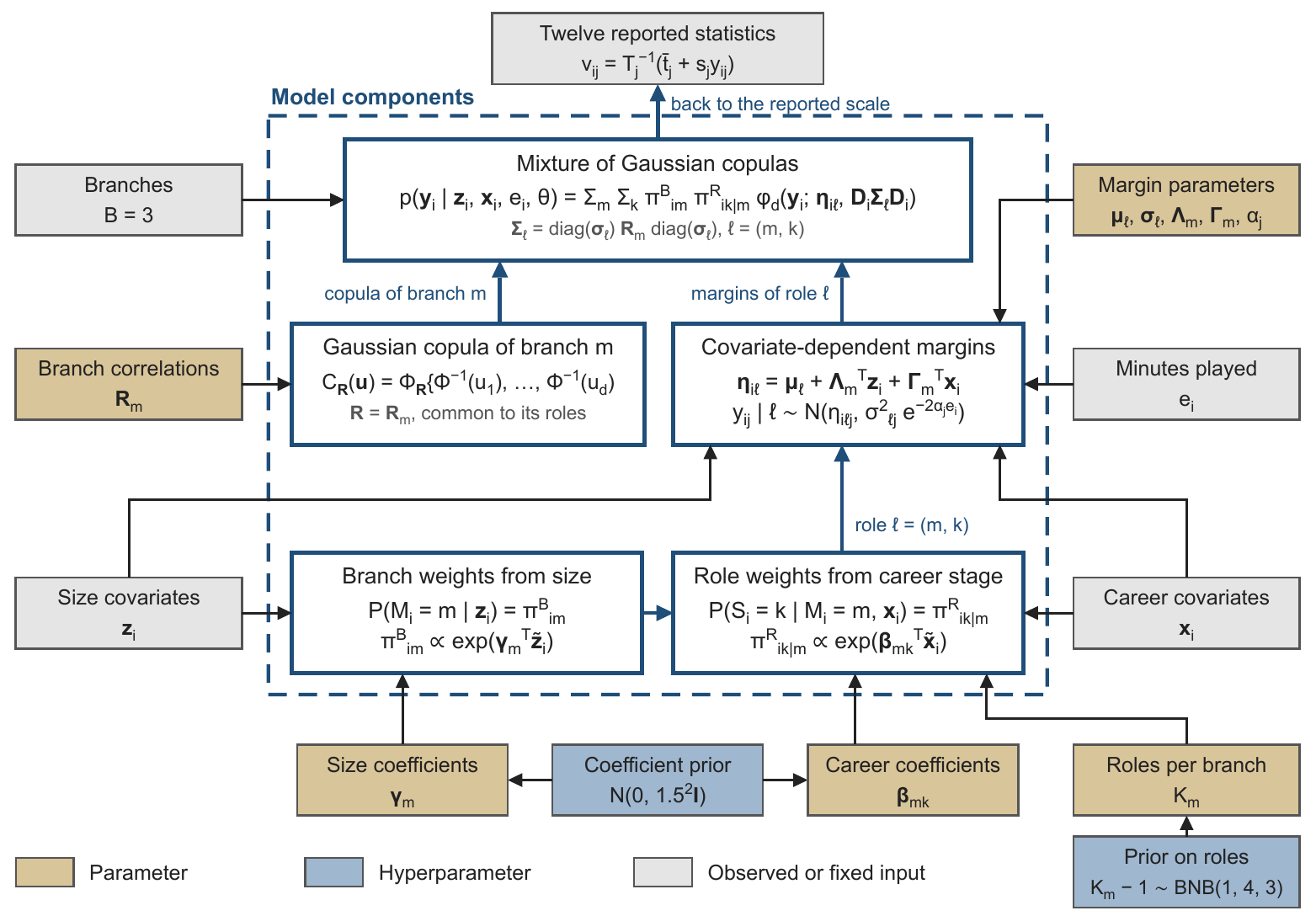}
\caption{Hierarchical representation of the two-tier copula mixture. Blue arrows connect model components; black arrows connect parameters and inputs to their components. Tan boxes are parameters, light blue boxes hyperparameters, gray boxes observed or fixed quantities.}\label{fig:model}
\end{figure}

The model places each player-season in one branch and one role within that branch (Figure~\ref{fig:model}). Size sets the prior probabilities of the branches, and career stage sets those of the roles. Both shift the expected statistics, which follow a Gaussian copula with covariate-dependent margins within each role. The number of roles $K_m$ in each branch is unknown and has a prior (Section~\ref{sec:mfm}). The grouping of roles into branches is also unknown, as are the copula correlation matrices carrying dependence among the statistics. Section~\ref{sec:inference} computes the posterior over all three.

\subsection{Data and Notation}\label{sec:data}

We pool the 2021--22 to 2025--26 NBA regular seasons, keeping player-seasons with at least 20 games and 500 minutes. This gives 1,851 player-seasons of 638 players, with box-score totals and advanced metrics from Basketball-Reference \citep{basketballreference2025}. We use the first four seasons (1,474 player-seasons) for estimation and hold out 2025--26 (377). Each player-season has the twelve statistics of Table~\ref{tab:stats} (Appendix~\ref{app:details}): seven per-36-minute rates, usage rate (\USG{}), true shooting percentage (\TSP{}), two shot-profile rates and box plus-minus (BPM). Each is mapped to the real line by a monotone transformation and standardized on the estimation seasons. The \emph{size} covariates are listed height and weight for height (the standardized residual of weight on height; one standard deviation of height is 3.2\,in). The \emph{career} covariates are starter share (games started over games played, centered at 0.5), a contract-year indicator (29\% of player-seasons; Appendix~\ref{app:details}) and years in the league (0 for rookies) with its orthogonal square. The standardized log of minutes played scales the spread of the statistics.

For player-season $i=1,\dots,N$, let $v_{ij}$ be the reported value of statistic $j=1,\dots,d$ with $d=12$ (Table~\ref{tab:stats}), and let
\[
y_{ij}=\frac{T_j(v_{ij})-\bar t_j}{s_j},
\]
where $T_j$ is the increasing transformation of Table~\ref{tab:stats}, and $\bar t_j$ and $s_j$ are the mean and standard deviation of $T_j(v_{ij})$ over the estimation seasons. We collect the standardized statistics in $\yb_i=(y_{i1},\dots,y_{id})^\top$. The size covariates $\zb_i\in\RR^2$, career covariates $\xb_i\in\RR^4$ and minutes covariate $e_i$ are those described above. We write $\tilde\zb_i=(1,\zb_i^\top)^\top$ and $\tilde\xb_i=(1,\xb_i^\top)^\top$. A structure has $B$ branches with $K_m$ roles in branch $m$, totaling $K=\sum_mK_m$ roles. Role $k$ of branch $m$ is indexed by $\ell=(m,k)$. We name a structure by its branch sizes: the 3+2+1 structure has a branch of three roles, one of two and one of a single role.

\subsection{The Hierarchical Model}\label{sec:spec}

Let $M_i\in\{1,\dots,B\}$ be the branch of player-season $i$ and $S_i\in\{1,\dots,K_{M_i}\}$ its role within that branch. Given the covariates and parameters $\theta$, player-seasons are independent, and
\begin{align}
M_i\mid\zb_i&\sim\mathrm{Categorical}\bigl(\pi^{\mathrm B}_{i1},\dots,\pi^{\mathrm B}_{iB}\bigr),&
\pi^{\mathrm B}_{im}&=\frac{\exp(\bgamma_m^\top\tilde\zb_i)}{\sum_{m'=1}^{B}\exp(\bgamma_{m'}^\top\tilde\zb_i)},
\label{eq:branch-weights}\\
S_i\mid M_i=m,\,\xb_i&\sim\mathrm{Categorical}\bigl(\pi^{\mathrm R}_{i1\mid m},\dots,\pi^{\mathrm R}_{iK_m\mid m}\bigr),&
\pi^{\mathrm R}_{ik\mid m}&=\frac{\exp(\bbeta_{mk}^\top\tilde\xb_i)}{\sum_{k'=1}^{K_m}\exp(\bbeta_{mk'}^\top\tilde\xb_i)},
\label{eq:role-weights}\\
\yb_i\mid M_i=m,\,S_i=k,\,\zb_i,\xb_i,e_i&\sim\mathcal N_d\bigl(\boldsymbol\eta_{i\ell},\;\Db_i\bSigma_\ell\Db_i\bigr),&
\ell&=(m,k),\label{eq:within-role}
\end{align}
with $\bgamma_1=\mathbf 0$ and $\bbeta_{m1}=\mathbf 0$ as reference categories. The conditional mean, minutes scaling and covariance of role $\ell=(m,k)$ are
\begin{equation}\label{eq:role-moments}
\boldsymbol\eta_{i\ell}=\bmu_\ell+\bLambda_m^\top\zb_i+\boldsymbol\Gamma_m^\top\xb_i,\qquad
\Db_i=\operatorname{diag}\bigl(e^{-\alpha_1e_i},\dots,e^{-\alpha_de_i}\bigr),\qquad
\bSigma_\ell=\operatorname{diag}(\bsigma_\ell)\,\Rb_m\operatorname{diag}(\bsigma_\ell).
\end{equation}

\paragraph{Branch and role weights.} The branch weights \eqref{eq:branch-weights} are multinomial logits in size. The role weights \eqref{eq:role-weights} are multinomial logits in career covariates, with branch-specific coefficients. The prior probability of role $\ell=(m,k)$ is $\pi_{i\ell}=\pi^{\mathrm B}_{im}\,\pi^{\mathrm R}_{ik\mid m}$.

\paragraph{Statistics within a role.} The mean of role $\ell$ combines its baseline $\bmu_\ell$ with a size shift $\bLambda_m\in\RR^{2\times d}$ and a career shift $\boldsymbol\Gamma_m\in\RR^{4\times d}$, both shared across roles in branch $m$. Career covariates therefore enter twice: through the role weights they set which role a player is likely to hold, and through $\boldsymbol\Gamma_m$ they shift expected statistics within that role. The spread of statistic $j$ shrinks with minutes at a rate $\alpha_j$ common to all roles.

Summing over branch and role, the density of player-season $i$ is
\begin{equation}\label{eq:mixture}
p(\yb_i\mid\zb_i,\xb_i,e_i,\theta)=\sum_{m=1}^{B}\sum_{k=1}^{K_m}\pi^{\mathrm B}_{im}\,\pi^{\mathrm R}_{ik\mid m}\;
\phi_d\bigl(\yb_i;\,\boldsymbol\eta_{i\ell},\,\Db_i\bSigma_\ell\Db_i\bigr),
\end{equation}
where $\phi_d$ is the $d$-variate normal density. The likelihood of the estimation data $\mathcal D$ is the product of \eqref{eq:mixture} over its $N=1{,}474$ player-seasons.

\paragraph{A Gaussian copula with covariate-dependent margins.}\label{sec:copula} Because each $T_j$ is increasing, \eqref{eq:within-role} specifies the reported statistics in copula form. Given role $\ell=(m,k)$, statistic $j$ has distribution function
\begin{equation}\label{eq:margin}
F_{ij\ell}(v)=\PP(v_{ij}\le v\mid M_i=m,S_i=k)
=\Phi\!\left[\frac{\{T_j(v)-\bar t_j\}/s_j-\eta_{i\ell j}}{\sigma_{\ell j}\,e^{-\alpha_je_i}}\right],
\end{equation}
where $\Phi$ is the standard normal distribution function. The joint distribution function of the twelve statistics is
\begin{equation}\label{eq:copula}
\PP(v_{i1}\le v_1,\dots,v_{id}\le v_d\mid M_i=m,S_i=k)=C_{\Rb_m}\bigl\{F_{i1\ell}(v_1),\dots,F_{id\ell}(v_d)\bigr\},
\end{equation}
where $C_{\Rb}(u_1,\dots,u_d)=\Phi_{\Rb}\{\Phi^{-1}(u_1),\dots,\Phi^{-1}(u_d)\}$ is the Gaussian copula with correlation matrix $\Rb$. The margins \eqref{eq:margin} carry everything that depends on the player: role, size, career stage and minutes. The copula governs dependence among the statistics and depends only on the branch.

\subsection{Priors and Posterior}\label{sec:priors}

We assign independent priors $\bgamma_m,\bbeta_{mk}\sim\mathcal N(\mathbf 0,1.5^2\mathbf I)$ to weight coefficients and $\bmu_\ell\sim\mathcal N_d(\mathbf 0,3^2\mathbf I)$ to role means. The entries of $\bLambda_m$ and $\boldsymbol\Gamma_m$, the minutes exponents $\alpha_j$ and the log standard deviations $\log\sigma_{\ell j}$ are independent $\mathcal N(0,1)$. Each correlation matrix $\Rb_m$ has a proper prior built from normalized Cholesky rows (Appendix~\ref{app:details}). With $p(\theta)$ the product of these priors, the posterior is
\begin{equation}\label{eq:posterior}
p(\theta\mid\mathcal D)\;\propto\;p(\theta)\prod_{i=1}^{N}p(\yb_i\mid\zb_i,\xb_i,e_i,\theta)
\prod_{\ell=1}^{K}\Bigl\{|\bSigma_\ell|^{-1/2}\,e^{-0.05\operatorname{tr}(\bSigma_\ell^{-1})}\,\bar\pi_\ell^{\,a-1}\Bigr\},
\qquad \bar\pi_\ell=\frac1N\sum_{i=1}^{N}\pi_{i\ell}.
\end{equation}
The factor of inverse-Wishart form keeps each role's covariance away from singularity. The factor $\bar\pi_\ell^{\,a-1}$, with $a=2$, is a Dirichlet term on the role weights averaged over player-seasons. It vanishes as a role's average weight goes to zero, keeping every role populated \citep{rousseau2011asymptotic, malsiner2016model}.

\paragraph{Memberships and labels.}\label{sec:memberships} Given $\theta$, the posterior probability that player-season $i$ holds role $\ell$ is
\begin{equation}\label{eq:membership}
w_{i\ell}(\theta)=\frac{\pi_{i\ell}\,\phi_d(\yb_i;\boldsymbol\eta_{i\ell},\Db_i\bSigma_\ell\Db_i)}
{\sum_{\ell'=1}^{K}\pi_{i\ell'}\,\phi_d(\yb_i;\boldsymbol\eta_{i\ell'},\Db_i\bSigma_{\ell'}\Db_i)},
\end{equation}
and its average over posterior draws is the player-season's posterior membership in the role. The likelihood is invariant to permuting roles within a branch. It is also invariant to swapping two branches with the same number of roles and re-expressing weight coefficients against the new reference categories. The posterior therefore has one copy of each mode per relabeling. The masses of these copies enter the marginal likelihood of a structure, and we summarize one copy with every draw relabeled to the mode (Section~\ref{sec:inference}).

\subsection{The Number of Roles}\label{sec:mfm}

As in mixtures of finite mixtures (MFM; \citealp{miller2018mixture, fruhwirth2021generalized}), we place a prior on the number of roles in each branch, independently across branches:
\begin{equation}\label{eq:mfm-prior}
K_m-1\sim\mathrm{BNB}(1,4,3),\qquad m=1,\dots,B,
\end{equation}
the beta-negative-binomial prior of \citet{fruhwirth2021generalized}. It assigns one, two and three roles prior probabilities 0.571, 0.214 and 0.095.

Because branches are unordered, a structure $s$ collects the prior mass of all its distinct orderings. Its posterior probability is
\begin{equation}\label{eq:structure-posterior}
\begin{aligned}
p(s\mid\mathcal D)&\propto p(s)\,p(\mathcal D\mid s),\qquad
p(s)=\sum_{(K_1,\dots,K_B)\in\mathcal O(s)}\;\prod_{m=1}^{B}p(K_m),\\
p(\mathcal D\mid s)&=\int p(\mathcal D\mid\theta,s)\,p(\theta\mid s)\,d\theta,
\end{aligned}
\end{equation}
where $\mathcal O(s)$ is the set of distinct orderings of the branch sizes of $s$ (three for 2+2+1, six for 3+2+1).

%% file: sections/03_computation.tex
\section{Posterior Computation}\label{sec:inference}

The posterior of Section~\ref{sec:model} raises the first two obstacles of the introduction: it has many local modes, and comparing structures requires each structure's marginal likelihood with the prior normalized and every relabeled copy of a mode counted. To answer both, we present a mode search with regrouping restarts (Algorithm~\ref{alg:mode}), a posterior sampler with aligned role labels (Appendix~\ref{app:estimation}) and the marginal likelihood of each structure (Algorithm~\ref{alg:marginal}), which gives the posterior over structures \eqref{eq:structure-posterior}.

\paragraph{Posterior mode.} Algorithm~\ref{alg:mode} maximizes the log posterior \eqref{eq:posterior} by L-BFGS with exact gradients in JAX from 16 starts. From the best optimum, we restart once for every other grouping of its roles into branches of the same sizes (the other 59 of the 60 groupings of a 3+2+1 structure). These regrouping restarts matter because $k$-means pools player-seasons by statistics alone, so every start can settle in a grouping that pairs roles by usage rather than size. The restarts improved on the best $k$-means start for every candidate structure (Section~\ref{sec:study}).

\begin{algorithm}[tbp]
\caption{Posterior mode of a structure, with regrouping restarts}\label{alg:mode}
\begin{algorithmic}[1]
\REQUIRE branch sizes $K_1,\dots,K_B$; data $\mathcal D$; $R=16$ starts
\FOR{$r=1,\dots,R$}
  \STATE cluster the player-seasons by $k$-means on the statistics into $B$ groups, ordered by mean assists minus
  offensive rebounds; split group $m$ by $k$-means into $K_m$ roles, ordered by mean usage
  \STATE initialize every role from its members; $\theta_r\gets$ L-BFGS maximizer of $\log p(\theta\mid\mathcal D)$
  with exact gradients
\ENDFOR
\STATE $\hat\theta\gets$ the best of $\theta_1,\dots,\theta_R$
\FOR{every other grouping $g$ of the roles of $\hat\theta$ into branches of sizes $K_1,\dots,K_B$}
  \STATE initialize every role from the members of its role under $\hat\theta$, in the branch that $g$ gives it
  \STATE $\theta_g\gets$ L-BFGS maximizer from this start
\ENDFOR
\RETURN the best of $\hat\theta$ and the $\theta_g$
\end{algorithmic}
\end{algorithm}

\paragraph{Posterior sampling and relabeling.} Starting at the mode, we sample the posterior with the No-U-Turn sampler (NUTS; \citealp{hoffman2014nuts}) in NumPyro \citep{phan2019numpyro}, running four chains of 1,000 warm-up and 1,000 retained iterations. Convergence is judged by split $\hat R$ and effective sample sizes \citep{vehtari2021rank} of the log posterior and total log-likelihood, which do not depend on labels. Each draw is relabeled to the mode \citep{stephens2000dealing}, as Appendix~\ref{app:estimation} details.

\paragraph{The marginal likelihood of a structure.} Within one structure, sampling needs the posterior \eqref{eq:posterior} only up to its normalizing constant. The posterior over structures \eqref{eq:structure-posterior}, however, requires the marginal likelihood with the prior normalized:
\begin{equation}\label{eq:marginal}
p(\mathcal D\mid s)=\frac{1}{Z_s}\int p(\mathcal D\mid\theta,s)\,\tilde p(\theta\mid s)\,d\theta,\qquad
Z_s=\int\tilde p(\theta\mid s)\,d\theta,
\end{equation}
where $\tilde p(\theta\mid s)$ is the product of the prior factors in \eqref{eq:posterior} without their constants.

Algorithm~\ref{alg:marginal} computes \eqref{eq:marginal} in three parts. Warp-III bridge sampling \citep{meng1996simulating, meng2002warp, gronau2017tutorial} bridges posterior draws to a standard normal, estimating the integral over the region of the sampled copy of the mode. The six splits of the four chains (two for the center, two for the bridge) give six estimates; their mean is the estimate and their range shows precision. The other copies of the mode (Section~\ref{sec:memberships}) then add their masses, each estimated as a posterior mean of a density ratio. For 3+2+1, the twelve copies add 8.19 log units instead of $\log 12=2.48$, because the prior on weight coefficients, written against a reference role, changes when roles in the three-role branch are relabeled. Finally, a run enters the posterior over structures only when its chains converge, its six splits warp the draws alike and its roles meet the size conditions of Algorithm~\ref{alg:marginal} and of the selection rule of Section~\ref{sec:study}. A run that empties a role is set aside: it has fewer filled roles than its structure \citep{fruhwirth2021generalized}, and the structure without that role is among the candidates.

\begin{algorithm}[tbp]
\caption{Marginal likelihood of a structure $s$}\label{alg:marginal}
\begin{algorithmic}[1]
\REQUIRE for every run of Algorithm~\ref{alg:mode} and of the sampler on $s$: its mode $\hat\theta$ and four
chains of draws; $\tilde p(\theta\mid\mathcal D)$, the posterior \eqref{eq:posterior} without its constant
\FOR{every run}
  \IF{split $\hat R$ of the log posterior exceeds 1.05}
    \STATE set the run aside as not converged
  \ENDIF
  \IF{some role holds less than 3\% of the player-seasons on average, or less than 1\% in more than 5\% of the
  draws}
    \STATE set the run aside for the size of its roles
  \ENDIF
  \STATE $\mathbf H\gets$ negative Hessian of $\log\tilde p(\theta\mid\mathcal D)$ at $\hat\theta$
  \FOR{each of the six splits of the chains into two pairs}
    \STATE $\bar\theta\gets$ mean of the first pair; warp the draws of the second pair to
    $\eta=\mathbf H^{1/2}(\theta-\bar\theta)$, with the warped density symmetrized about $\bar\theta$
    \STATE estimate $\log\int\tilde p(\theta\mid\mathcal D)\,d\theta$ by bridge sampling between the warped draws
    and as many standard normal draws
  \ENDFOR
  \IF{the mean squared warped norms of the six splits differ by more than a factor of 1.5}
    \STATE set the run aside as having chains in different modes
  \ENDIF
  \STATE $\log\hat I\gets$ the mean of the six estimates; repeat them with $\mathbf H$ rescaled to unit mean squared
  warped norm, as a check
  \STATE $\log\hat c\gets\log\sum_{\pi}\widehat{\EE}\bigl[\tilde p(\pi\theta\mid\mathcal D)/\tilde
  p(\theta\mid\mathcal D)\bigr]$ over the relabelings $\pi$ of the roles, averaged over 1,600 posterior draws
\ENDFOR
\STATE average $\log\hat I+\log\hat c$ over runs that reach the same organization of the roles, and add the
organizations
\STATE subtract the log normalizing constant of the prior: the normal part in closed form; the inverse-Wishart part
by quadrature over the role spreads given each branch's correlation matrix and by Monte Carlo over that matrix's
prior; and the Dirichlet part by Monte Carlo over the weight coefficients (100,000 draws each)
\RETURN $\log p(\mathcal D\mid s)$
\end{algorithmic}
\end{algorithm}

\paragraph{Computational cost.} Every computation in this section builds on one operation: evaluating the log posterior and its gradient. For $N$ player-seasons, $K$ roles and $d$ statistics, whitening every player-season's statistics under every role costs $O(NKd^2)$, and the triangular factors add $O(Kd^3)$. Reverse-mode differentiation returns the gradient at a small multiple of this cost. On the NBA data ($N=1{,}474$, $K=6$, $d=12$, $P=591$ parameters), one evaluation takes about 1.2 ms. The time grows linearly in $N$ and $K$, from 0.64 ms for $K=3$ to 1.99 ms for $K=9$ (Table~\ref{tab:costs}; Figure~\ref{fig:cost}). The mode search runs $R+G(s)-1$ L-BFGS optimizations, where $G(s)=K!/c(s)$ is the number of groupings. Here $c(s)=\prod_mK_m!\prod_rn_r!$ counts the relabelings that map the structure onto itself, where $n_r$ is the number of branches with $r$ roles. The $K!$ role orderings fall into $G(s)$ groupings of $c(s)$ relabelings each, giving 60 groupings for 3+2+1 and 105 for 3+2+2. A NUTS iteration with maximum tree depth $h=8$ takes at most $2^h-1=255$ leapfrog steps of one gradient each. For an exact correlation, an error below $\varepsilon$ needs about $\log\varepsilon/\log|r|$ Hermite terms (at most 53 here), while Monte Carlo with $10^7$ draws per pair still errs by about $3\times10^{-4}$.

\begin{table}[tbp]
\centering
\caption{Cost of the computations. The 3+2+1 structure on the estimation seasons ($N=1{,}474$ player-seasons, $K=6$ roles, $d=12$ statistics), on one core of a Linux server ($T=2{,}000$ draws, $c(s)=12$ relabeled copies, $M=100{,}000$ prior draws); \texttt{multlcmm} on two cores. Figure~\ref{fig:cost} shows how the costs grow.}\label{tab:costs}
\small
\begin{tabularx}{\textwidth}{@{}>{\raggedright\arraybackslash}p{3.9cm}X>{\raggedleft\arraybackslash}p{1.9cm}@{}}
\toprule
Computation & Cost & Time\\
\midrule
Log posterior and gradient & $O(NKd^2)$ per evaluation; $P=591$ parameters & 1.2 ms\\
Mode search (Algorithm~\ref{alg:mode}) & $R+G(s)-1$ L-BFGS runs: $R=16$ starts, $G(s)=60$ groupings & 2.9 min\\
NUTS (Appendix~\ref{app:estimation}) & at most $2^h-1=255$ gradients per iteration; 158 on average & 6 min per chain\\
Marginal likelihood (Algorithm~\ref{alg:marginal}) & a Hessian; $6\times3T$ and $1{,}600\,c(s)$ posterior evaluations;
$O(MNK)$ for the Dirichlet constant & 3.4 min\\
Exact dependence (Proposition~\ref{prop:exact}) & about $\log\varepsilon/\log|r|$ Hermite terms per pair; 522 pairs & 0.7 s\\
Latent process mixture (\texttt{multlcmm}) & one to five classes, 200 random starts and class splits & 2 s to 30 min\\
\bottomrule
\end{tabularx}
\end{table}

%% file: sections/04_dependence.tex
\section{Exact Dependence and Latent Process Clustering}\label{sec:exact}

The copula sets dependence on the normal scores, whereas interpreting the roles requires rank orders, reported statistics and season counts. We compute the exact dependence the fitted mixture implies on those scales. We also show what common alternatives cannot represent: a latent class model or a mixture with one latent process per class, fitted by \texttt{multlcmm} \citep{proustlima2017estimation}. Proofs are in Appendix~\ref{app:proofs}.

\subsection{Dependence on Three Scales}\label{sec:scales}

We next establish the exact dependence on these scales and its mixture decomposition.

\begin{proposition}[Exact dependence of the copula mixture]\label{prop:exact}
Fix a role $\ell$ of branch $m$, the covariates and two statistics $j\neq j'$ with copula correlation
$r=(\Rb_m)_{jj'}$. Let $(Z_1,Z_2)$ be standard normal with correlation $r$, $\varphi$ the standard normal density and
$\mathrm{He}_n$ the $n$th probabilists' Hermite polynomial.
\begin{enumerate}[label=(\alph*), leftmargin=2em, itemsep=1pt, topsep=2pt]
\item Kendall's $\tau=\tfrac2\pi\arcsin r$ and Spearman's $\rho_S=\tfrac6\pi\arcsin\tfrac r2$, for the transformed and
the reported statistics alike, whatever the covariates and the minutes.
\item Let the role's margins map $Z_1$ and $Z_2$ to the reported statistics $g(Z_1)$ and $h(Z_2)$, with standard
deviations $\sigma_g,\sigma_h$ and Hermite coefficients $a_n=\EE\{g(Z)\mathrm{He}_n(Z)\}/\sqrt{n!}$ and $b_n$ likewise.
Their Pearson correlation is $\rho_P(r)=\sum_{n\ge1}r^na_nb_n/(\sigma_g\sigma_h)$. It satisfies $|\rho_P(r)|\le|r|$
and is nondecreasing in $r$, and stopping the sum after $N$ terms errs by at most
$|r|^{N+1}\{1-\sum_{n\le N}a_n^2/\sigma_g^2\}^{1/2}\{1-\sum_{n\le N}b_n^2/\sigma_h^2\}^{1/2}$.
\item For a season count $C=\lfloor\exp(\mu+sZ)\rfloor$, part (b) holds with the exact coefficients
$a_n=\sum_{q\ge1}\varphi(c_q)\mathrm{He}_{n-1}(c_q)/\sqrt{n!}$, where $c_q=(\log q-\mu)/s$.
\item Over player-seasons, the covariance of the transformed statistics is $\mathbf W+\mathbf B+\mathbf X$, with the
within-role part $\mathbf W=\EE_i\sum_\ell\pi_{i\ell}\Db_i\bSigma_\ell\Db_i$, the between-role part
$\mathbf B=\EE_i\sum_\ell\pi_{i\ell}(\boldsymbol\eta_{i\ell}-\bar{\boldsymbol\eta}_i)
(\boldsymbol\eta_{i\ell}-\bar{\boldsymbol\eta}_i)^\top$ and the covariate part
$\mathbf X=\operatorname{Cov}_i(\bar{\boldsymbol\eta}_i)$, where $\bar{\boldsymbol\eta}_i=\sum_\ell\pi_{i\ell}
\boldsymbol\eta_{i\ell}$.
\end{enumerate}
\end{proposition}

\begin{figure}[tbp]
\centering
\includegraphics{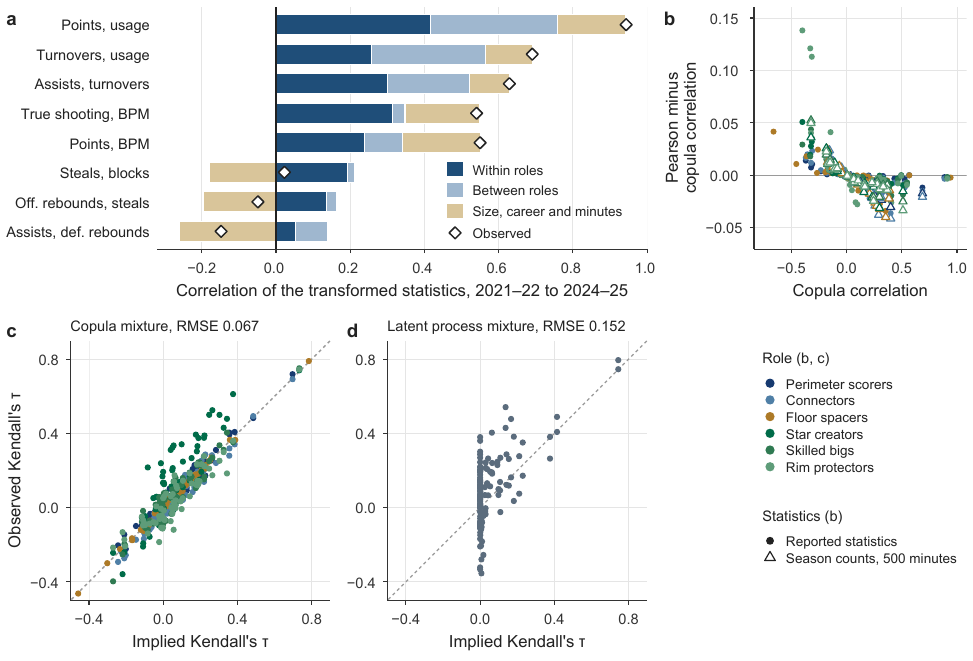}
\caption{Exact dependence of the copula mixture and of a latent process mixture. (a) Correlations of the transformed statistics over the estimation seasons (Proposition~\ref{prop:exact}(d)). (b) The Pearson correlation of the reported statistics and of the season counts at 500 minutes minus the copula correlation (Proposition~\ref{prop:exact}(b, c)). (c) Implied against observed Kendall's $\tau$ for the 396 pairs of statistics within the copula mixture's roles, and (d) for the 132 pairs within the two classes of the latent process mixture.}\label{fig:dependence}
\end{figure}

Parts (a) to (c) hold for any Gaussian copula with given margins, such as NORTA inputs, and part (d) for any mixture. On the fit, every Pearson value carries a truncation bound below $10^{-12}$. Reported-scale correlations are each smaller in magnitude than their copula counterparts, by at most 0.14 (Figure~\ref{fig:dependence}b).

The decomposition of part~(d) shows why within-role dependence matters (Figure~\ref{fig:dependence}a). The model reproduces observed correlations of the transformed statistics to within 0.033, with 36\% of their off-diagonal structure within roles. For instance, steals and blocks move together within every role except the bigs (within-role part $+0.19$), while size and career stage pull them apart ($-0.18$); the observed correlation is 0.02. Checking the Gaussian form itself, a second stage with vine copulas (Appendices~\ref{app:details} and~\ref{app:dependence}) finds clear departures in four of the six roles, strongest among rim protectors.

\subsection{What Latent Process Clustering Can Represent}\label{sec:latent}

A latent class model assumes the statistics are independent given the class, whereas the latent process mixture of \texttt{multlcmm} relaxes this with one latent process per class. Propositions~\ref{prop:local} and~\ref{prop:process} characterize what each can represent.

\begin{proposition}[Local independence]\label{prop:local}
Consider a finite mixture, with weights that may depend on covariates $\mathbf x$, in which the statistics are
independent given the class and $\mathbf x$. Within a class every correlation is zero, on every scale. Given $\mathbf
x$, the covariance of the statistics is $\mathbf D(\mathbf x)+\mathbf B(\mathbf x)$, with $\mathbf D(\mathbf x)$
diagonal, $\mathbf B(\mathbf x)\succeq0$ and $\operatorname{rank}\mathbf B(\mathbf x)$ at most the number of classes
minus one. To reproduce the covariance of a role with $d=12$ statistics, such a mixture needs at least 9 classes,
for every covariance matrix outside a set of Lebesgue measure zero.
\end{proposition}

\begin{proposition}[One latent process]\label{prop:process}
Let the statistics within class $g$, given covariates $\mathbf x$, be $Y_j=H_j\{c_{gj}(\mathbf x)+U+\varepsilon_j\}$ for
$j=1,\dots,d$, with $H_j$ strictly increasing, $U\sim\mathcal N(0,1)$ and $\varepsilon_j\sim\mathcal N(0,\sigma_j^2)$
independent, and $c_{gj}(\mathbf x)=\mu_g+\mathbf x^\top(\bbeta+\bgamma_j)$. This is the latent process mixture of
\texttt{multlcmm} \citep{proustlima2017estimation} for one observation per player-season.
\begin{enumerate}[label=(\alph*), leftmargin=2em, itemsep=1pt, topsep=2pt]
\item Within a class, the latent correlation of $Y_j$ and $Y_{j'}$ is $\alpha_j\alpha_{j'}$, with
$\alpha_j=(1+\sigma_j^2)^{-1/2}\in[0,1]$. Every within-class Kendall's $\tau$ and Spearman's $\rho_S$ is therefore
nonnegative, and so is the product of the latent correlations of any three statistics.
\item If $\mu_g>\mu_h$, each $Y_j$ is stochastically larger in class $g$ than in class $h$ at the same covariates.
\item Given $\mathbf x$, the statistics pooled over the classes are associated: $\operatorname{Cov}\{f(\mathbf
Y),f'(\mathbf Y)\}\ge0$ for all nondecreasing $f$ and $f'$.
\end{enumerate}
\end{proposition}

By Proposition~\ref{prop:process}, given the covariates, a latent process mixture cannot reproduce negative dependence, within its classes or pooled, for any links, covariate effects or number of classes. The fitted copulas have 17, 12 and 9 negative pairs in the guard, wing and big branches (posterior probability at least 0.975). For example, three-point and free-throw rates on the wings have $\tau=-0.46$.

Fitting \texttt{multlcmm} bears this out: its root mean square error against observed $\tau$ is 0.152 within its classes, versus 0.067 within the copula mixture's roles (Figure~\ref{fig:dependence}c,d). With linear links over one to five classes (Appendix~\ref{app:comparison}), BIC selects two classes (usage tiers of 77\% and 23\% of player-seasons). Its implied within-class $\tau$ lies between 0 and 0.74, while 31 of the 132 observed within-class $\tau$ fall below $-0.05$.

%% file: sections/05_study.tex
\section{Computational Study}\label{sec:study}

We evaluate the three components on the NBA data (Section~\ref{sec:structures}) and in a simulation study with comparison methods and ablations (Section~\ref{sec:costs}).

\subsection{The Posterior over Structures}\label{sec:structures}

The candidate structures have three branches of one to three roles: 2+1+1, 2+2+1, 3+2+1, 2+2+2, 3+2+2 and 3+3+1. We run 3+2+1 in both branch orders, splitting either the guards or the bigs into three roles. Regrouping restarts improve on the best $k$-means start by 94 units for the bigs-split 3+2+1 and by 5 to 95 for the other six runs. More starts do not close the gap: the best of 128 $k$-means starts still trails the regrouped mode by 5 to 84 units. Its partition agrees with the mode's at an adjusted Rand index (ARI; 1 for identical partitions, 0 for chance agreement) of only 0.28 to 0.55 (Appendix~\ref{app:estimation}).

\begin{figure}[tbp]
\centering
\includegraphics{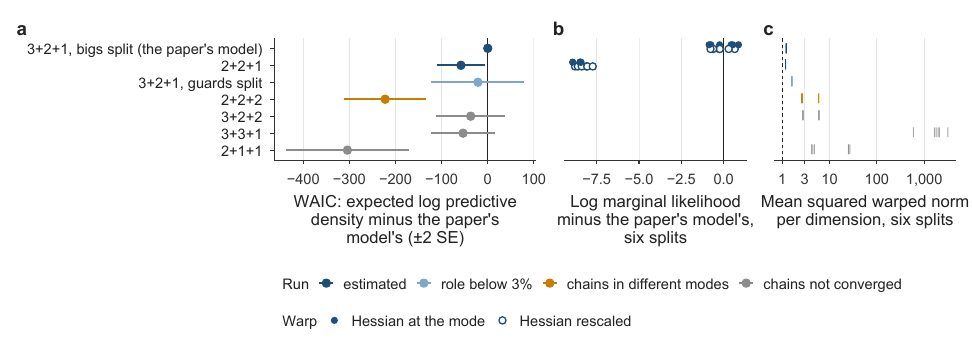}
\caption{The candidate structures. (a) Expected log predictive density by WAIC minus that of 3+2+1, the paper's model, with two standard errors over players. (b) For the runs that enter the posterior over structures, the log marginal likelihood relative to 3+2+1. (c) Mean squared warped norm per dimension of each split's posterior draws, on a log scale; the dashed line marks 1, its value for a Gaussian posterior with the Hessian at the mode.}\label{fig:structures}
\end{figure}

Only two of these runs enter the posterior over structures: the bigs-split 3+2+1 and 2+2+1. The guards-split run converges, but its third guard role holds only 1.8\% of player-seasons, below the 3\% that Algorithm~\ref{alg:marginal} requires of every role. The chains of 2+2+2 converge ($\hat R$ 1.02) but sit in different modes (Figure~\ref{fig:structures}c). Those of 3+2+2, 2+1+1 and 3+3+1 do not converge ($\hat R$ of 1.16, 1.75 and 2.75).

For the entering runs, the six split estimates lie within 1.7 log units for the bigs-split 3+2+1 and 0.5 for 2+2+1 (Figure~\ref{fig:structures}b). In contrast, the guards-split estimates spread over 15. The prior constant adds a Monte Carlo error of 0.8 to 1.0 log units.

The posterior puts probability 0.9998 on 3+2+1, a log Bayes factor of 8.6 over 2+2+1 under the BNB(1, 4, 3) prior of Section~\ref{sec:mfm}. A Poisson(1) prior on $K_m-1$ and a uniform prior over structures give the same result; the priors of the two structures differ by at most 0.12 on the log scale. Neither seven-role structure converges. Each part of Algorithm~\ref{alg:marginal} moves this log Bayes factor (Appendix~\ref{app:estimation}). Without the prior's normalizing constant it would be 38.7 instead of 8.6. Counting relabeled copies by number rather than mass gives 2.5, and the Laplace approximation yields 6.6.

\paragraph{Choosing the structure.} Because a posterior over component counts can favor more components under a misspecified component model \citep{cai2021finite}, we also compare structures by the widely applicable information criterion \citep[WAIC;][]{watanabe2010asymptotic, vehtari2017practical}. Among runs meeting the same rule (converged chains, every role at least 3\%, no emptied role; Appendix~\ref{app:estimation}), the bigs-split 3+2+1 predicts better than 2+2+1 by 58 (SE 26). Its smallest role holds 3.8\% of player-seasons; no candidate predicts better (Figure~\ref{fig:structures}a).

\paragraph{The paper's model.} We adopt the bigs-split 3+2+1 as the paper's model. It splits the interior bigs of 2+2+1 into rim protectors (9.2\% of player-seasons) and skilled bigs (10.6\%), leaving the other four roles essentially unchanged. With its two big roles merged, 90\% of the 1,474 player-seasons keep their most likely role (ARI 0.77 with the 2+2+1 roles).

\subsection{Recovery, Comparison Methods and Ablations}\label{sec:costs}

\paragraph{Design.} We simulate from the fitted 3+2+1 model, adding tails to its copulas between assists and turnovers and between three-point and free-throw rates (Appendix~\ref{app:simulation}). Each of four scenarios has 50 replicates, with 1,500 player-seasons for fitting and as many for testing. The scenarios are: as fitted; better-separated roles (every role's spread multiplied by 0.6); size and career shifts in the margins set to zero; and independent statistics within each role. We fit the comparison methods of Section~\ref{sec:comparison} and six ablations, each dropping one component. We score each method by held-out log density at one fitted value, as in Section~\ref{sec:comparison}, and by the ARI of its classes with the true roles.

\begin{figure}[tbp]
\centering
\includegraphics{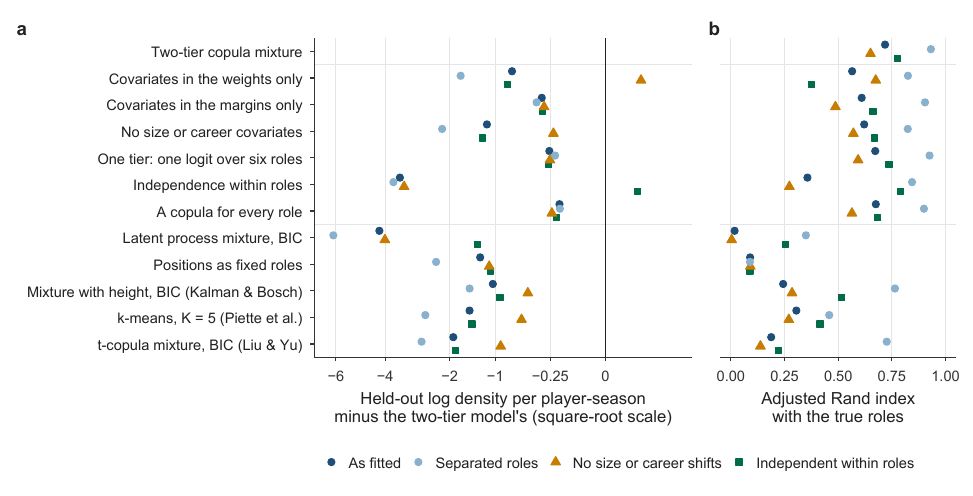}
\caption{Simulation with the comparison methods and the ablations. Means over 50 replicates per scenario. Standard errors are at most 0.02, smaller than the symbols, so error bars are omitted. (a)~Held-out log density per player-season minus the two-tier model's. (b)~Adjusted Rand index of each method's classes with the true roles. Table~\ref{tab:simall} lists every method.}\label{fig:simulation}
\end{figure}

\paragraph{Comparison methods.} The two-tier model describes held-out data better than every competitor in all four scenarios (Figure~\ref{fig:simulation}a). As fitted, published clusterings trail by 1.05 to 2.08, listed positions as fixed roles by 1.29 and the latent process mixture by 4.2. Our model also recovers the roles best, reaching ARI 0.72 against 0.75 at the true parameters (Figure~\ref{fig:simulation}b). Published clusterings come closest when the margins have no size and career shifts, where the mixture with height trails by 0.50 instead of 1.05. Because the clusterings miss these shifts, their classes absorb size. Listed positions explain 71\% of height variance, against 47\% for the true roles and 47\% to 48\% for the model's. With well-separated roles, a Gaussian mixture reaches ARI 0.78 against 0.93 and trails by 2.39.

\paragraph{Ablations.} Each model component matters where the data have the feature it represents. Assuming independence within roles costs 3.3 to 3.7 and lowers the as-fitted ARI from 0.72 to 0.36; estimating the copula when statistics are independent costs 0.09. With size and career covariates in the role weights only, the fit drops by 0.72 as fitted and the roles absorb size (58\% of height variance). Without marginal shifts, that fit is 0.11 higher. Dropping those covariates altogether costs 1.16 to 2.20, but only 0.22 without the shifts. With covariates in the margins only, the fit falls by 0.31 to 0.39; one tier instead of two costs 0.21 to 0.27. A copula for every role instead of every branch costs 0.17 to 0.24.

\paragraph{The computations.} Without regrouping restarts, the best of 16 $k$-means starts ends in a worse mode in 80\% to 100\% of replicates across the four scenarios. With 128 starts, those shares fall only to 48\% as fitted and 88\% for separated roles (Appendix~\ref{app:simulation}). We also simulate from the paper's 3+2+1 model and the 2+2+1 fit (20 replicates each, four candidate structures). In every replicate, the posterior over structures puts its mass on the true structure, as do WAIC, BIC and the Laplace approximation (Appendix~\ref{app:simulation}). Recovery requires the role-size conditions: runs of overfitted structures empty a role and their bridge estimates spread over hundreds of log units. Without these conditions, the posterior would pick an overfitted structure in 39 of 40 replicates.

%% file: sections/06_scouting.tex
\section{Scouting with the Model}\label{sec:results}

\subsection{Six Roles in Three Branches}\label{sec:roles}

\begin{figure}[tbp]
\centering
\includegraphics{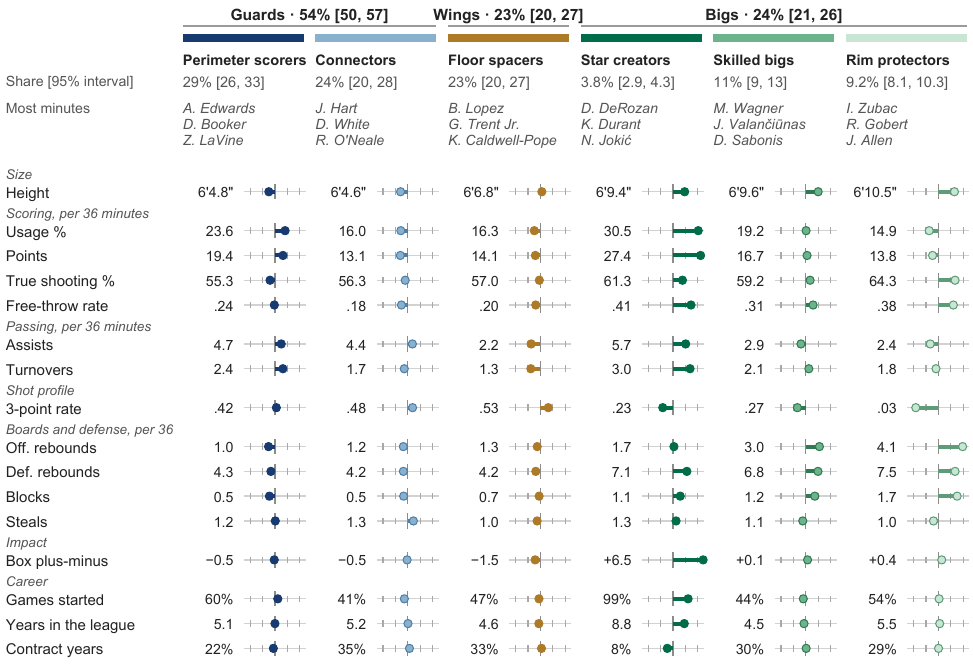}
\caption{Six roles in three branches. Each column is a role, with its posterior share of player-seasons (95\% interval). Each row gives the membership-weighted average of a reported statistic over the estimation seasons, before any adjustment for size or career, as a value and as a dot on a track centered at the league average, with ticks at one and two league standard deviations.}\label{fig:roles}
\end{figure}

The 3+2+1 structure has six roles across three branches (Figure~\ref{fig:roles}). The guard branch (54\% of player-seasons) splits by load. \emph{Perimeter scorers} (29\%) use 23.6\% of plays, whereas \emph{connectors} (24\%) use 16.0\% of plays with nearly as many assists and take half their shots from three. The wing branch has one role, \emph{floor spacers} (23\%), who take more than half their shots from three and pass little. The big branch (24\%) holds three roles. \emph{Rim protectors} (9.2\%) block shots and rarely shoot from three; \emph{skilled bigs} (10.6\%) score and pass more, taking a quarter of their shots from three. \emph{Star creators} (3.8\%) have 30.5\% usage, 27.4 points, 7.1 defensive rebounds per 36 minutes and a box plus-minus of $+6.5$.

Returning to the opening example, Nikola Joki\'c (2023--24) and Shai Gilgeous-Alexander (2024--25) are both star creators with posterior membership 1.00. Yet size gives the big branch a prior probability of 0.93 for Joki\'c and only 0.04 for Gilgeous-Alexander (Appendix~\ref{app:career}). Chris Paul (2022--23) leans toward the connectors (0.60).

\subsection{Scouting Young Players against Veterans}\label{sec:scouting}

We scout the 127 young players of 2025--26 (42 rookies, 45 second-year and 40 third-year players) against veterans in their fifth season or later, always from earlier classes. Each report uses 200 posterior draws and has four parts. A role card lists posterior role probabilities and 95\% intervals; playing against type compares the posterior with the role probabilities $\pi_{i\ell}$ from size and career stage alone. Veteran comparables are ranked by the similarity of the two seasons' whitened residuals within the same role, and a projection shows where the ten closest veteran seasons play (Appendix~\ref{app:additional} defines both similarities).

\begin{figure}[tbp]
\centering
\includegraphics{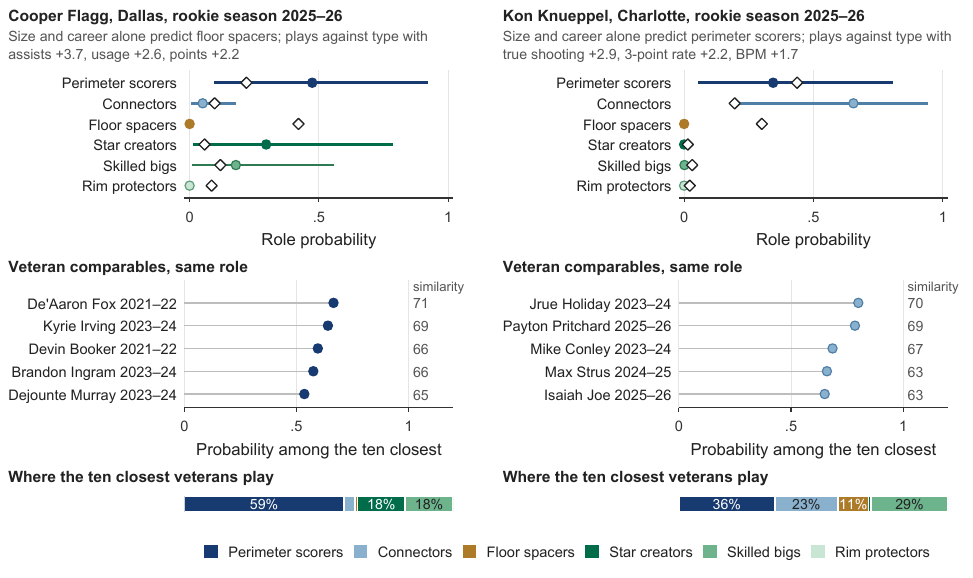}
\caption{Two rookie reports of 2025--26. Top: posterior role probabilities (dots) with 95\% intervals over 200 draws, against the probabilities from size and career stage alone (open diamonds). Middle: the five veteran comparables, ranked by the probability of being among the ten closest veteran seasons across draws. Bottom: the roles of the ten closest veteran seasons by the role-free similarity.}\label{fig:scouting}
\end{figure}

Figure~\ref{fig:scouting} illustrates these reports for two rookies. Cooper Flagg's size and career stage point to a floor spacer, but his assists, usage and points make him most likely a perimeter scorer (0.47), with chances of being a star creator (0.30) or a skilled big (0.18). His ten closest veterans play mostly as perimeter scorers (0.59). Kon Knueppel is a hybrid of connector (0.65) and perimeter scorer (0.34), yet his closest veterans split across perimeter scorers (0.36), skilled bigs (0.29) and connectors (0.23). The report shows that his role may still move, and toward which roles.

Young roles are less settled: 21.0\% of young player-seasons are hybrids (runner-up role probability at least 0.3), against 15.4\% of the others. Playing against type also persists. The further a season's role probabilities depart from those of size and career stage, the less likely a role change is next season (Spearman correlation $-0.18$, $p=0.0005$). Appendix~\ref{app:additional} tests the projections for a young player's later role. Where the closest veterans play improves the expected log score over his current role by 0.22 (SE 0.05) for the next season and 0.53 (SE 0.13) for his last observed season. These gains slightly exceed those of early-career transition rates (0.20, 0.42). Top-role accuracy does not improve; the gain lies in calibration.

\subsection{Where Did the Pass-First Point Guard Go?}\label{sec:playmakers}

In 2021--26, 79\% of the 144 pass-first seasons (at least 0.45 assists per point) belong to the connectors, a low-usage guard role. Fitted to 2011--16 and 2021--26 together with the paper's role organization and an era indicator (Appendix~\ref{app:playmakers}), the model keeps pass-first seasons with the guards in both eras (95\% and 92\%). Star creators grew from 0.7\% of player-seasons in 2011--16 to 3.3\% in 2021--26, rising from 4\% to 26\% of each season's ten leaders in assists per game.

\subsection{Roles, Positions and Published Clusterings}\label{sec:comparison}

\begin{figure}[tbp]
\centering
\includegraphics{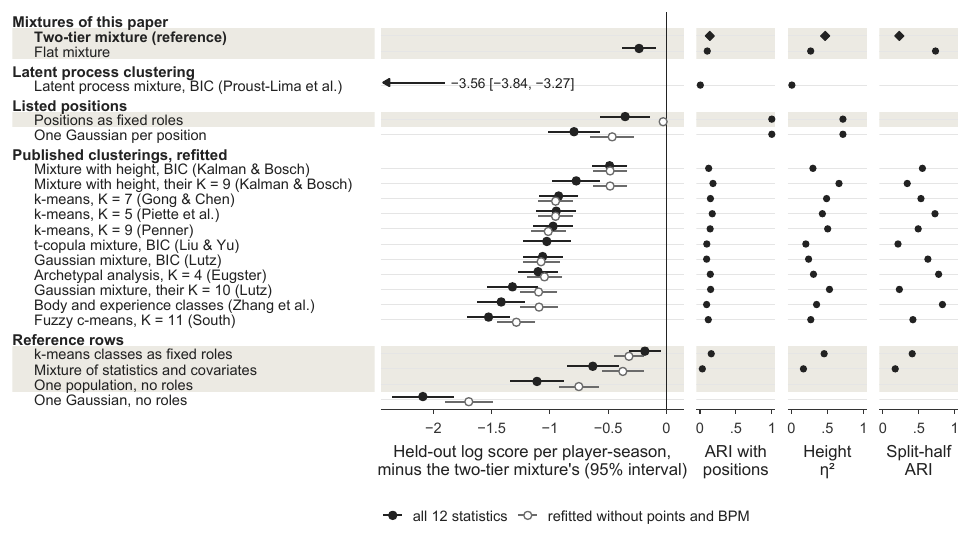}
\caption{Held-out comparison. Left: held-out log predictive density per player-season minus the two-tier model's, for fits to all twelve statistics (filled) and to the ten other than points and BPM (open); the flat mixture has three roles and one set of weights. Right: agreement of each method's classes with the listed positions (ARI), share of the variance of height they explain ($\eta^2$) and agreement between fits to the first two and the last two estimation seasons (split-half ARI). Shaded rows use size, the career covariates and minutes, as the two-tier model does.}\label{fig:comparison}
\end{figure}

We compare our model with listed positions, nine published clusterings and the latent process mixture (Section~\ref{sec:latent}). The clusterings are $k$-means \citep{piette2010scoring, gong2024estimating, penner2025player}, fuzzy $c$-means \citep{south2025basketball}, archetypal analysis \citep{eugster2012performance}, Gaussian mixtures with and without height \citep{lutz2012cluster, kalman2020lineup}, classes of height, weight and experience \citep{zhang2018clustering} and the $t$-copula mixture with gamma margins of \citet{liu2026dirichlet}. We score each method by log predictive density on the 377 player-seasons of 2025--26; a difference $\Delta$ means the held-out density is on average $e^\Delta$ times higher under one method than the other (Appendix~\ref{app:comparison}). Every competitor describes 2025--26 worse than the two-tier model (Figure~\ref{fig:comparison}; Table~\ref{tab:comparison}). Listed positions, used as fixed roles of our model, trail by 0.35 (SE 0.11). The best published clustering, a Gaussian mixture with height, trails by 0.49 and the others by 0.77 to 1.53. The latent process mixture trails by 3.56 (SE 0.15).

Ablations show that the copula within roles and the size and career covariates matter most (Appendix~\ref{app:comparison}). Independence within roles costs 2.79 per player-season. Dropping those covariates costs 0.85, while keeping them in the role weights only costs 0.43 or in the margins only 0.18. One tier instead of two costs 0.06 and a copula for every role 0.11, both within two standard errors. Against listed positions, the edge lies mainly in points, usage and box plus-minus (BPM); refitted without points and BPM, positions trail by only 0.03 (SE 0.10). The lead over the positions holds in ten of eleven seasons from 2015--16 to 2025--26 and is 0.20 (SE 0.16; Appendix~\ref{app:comparison-results}) as a forecast with the previous season's covariates.

%% file: sections/07_conclusion.tex
\section{Conclusion}\label{sec:discussion}

The computations developed here are not specific to basketball. The mode search with regrouping restarts applies to any mixture with components grouped into branches. For any mixture posterior known up to its constant, our marginal likelihoods combine the normalized prior, relabeling masses and bridge sampling with a rule for which runs to trust. Certified Hermite series give the dependence on three scales for any Gaussian copula with given margins, including NORTA inputs. In the NBA, the roles predict held-out data better than published clusterings and positions. They show that the pass-first point guard remains in a low-usage guard role while the assist lead moved to tall, high-usage creators.

Several limitations remain. The weights and level shifts describe associations, not effects. Posterior intervals treat player-seasons as independent and condition on the 3+2+1 structure, understating uncertainty for ambiguous roles. The taxonomy is less reproducible from half the data than $k$-means classes (Figure~\ref{fig:comparison}), the price of estimating dependence and structure jointly. Without season effects, the roles absorb league-wide changes in pace, style or rules. The Gaussian copula is a working assumption, symmetric and without tail dependence; the departures the vine stage detects would need another copula family. Roles may also reflect unmeasured drivers such as coaching, teammates or injuries. Regrouping restarts enumerate all $K!/c(s)$ role groupings, 105 for 3+2+2 but 5,775 for 4+4+4, so larger structures need a cheaper search.

Future work could sample across structures in one run, for example with a telescoping sampler \citep{fruhwirth2021generalized}, and let a player's role evolve as a hidden Markov chain driven by career covariates. Another direction is learning how dependence is organized: copula correlation matrices give its strength within each role, not which statistics relate directly or which relations roles share. Graphical regression fits directed acyclic graphs (DAGs) varying with covariates \citep{ni2019graphical}, and covariate-assisted graph learning ties graphs to a covariate-driven partition \citep{niu2023covariate, ni2022varying}. A role-specific DAG with a prior sharing edges across roles would cluster roles and infer their dependency structure together. Our computations would carry over, with regrouping restarts searching over graphs and Hermite series mapping a fitted graphical copula to reported scales.

Beyond methodology, a dynamic role model would support roster planning by projecting a player's likely roles over his contract. Role-specific DAGs would show coaches and front offices which statistics drive a role's performance. Fed into lineup optimization, player valuation, and draft and free-agency models, both would connect role taxonomies to the prescriptive questions of sports operations research and management science.

\paragraph{Data and code.} All data are public: box scores, advanced metrics and listed heights and weights come from Basketball-Reference; free-agent classes and options from Hoops Rumors; and extensions from the NBA's player-movement record. Code for the panel and every model will be made publicly available.

%% file: sections/A_appendix.tex
\section{Details of the Data and the Model}\label{app:details}

\paragraph{Panel construction.} We compute per-36 rates from season totals ($36\times$stat/minutes). Players traded within a season contribute their combined row, assigned to their last team. The Basketball-Reference player index supplies listed heights and weights. Weight for height is the standardized residual of weight regressed on height (5.5\,lb per inch). In the fifteen-season panel, assist rate (AST\%) and usage come from the advanced tables.

\paragraph{Fifteen seasons.} For the two-era comparison in Section~\ref{sec:playmakers} and earlier seasons in Appendix~\ref{app:comparison-results}, we build the same panel without contract data for 2011--12 to 2025--26. That panel includes 1,725 player-seasons in 2011--12 to 2015--16 and 1,851 in 2021--22 to 2025--26. Appendix~\ref{app:playmakers} describes the two-era model and its fit.

\begin{table}[tbp]
\centering
\caption{The twelve statistics and their transformations. Counts are season totals; FGA, FTA and 3PA are field-goal, free-throw and three-point attempts. Definitions follow \citet{basketballreference2025}.}\label{tab:stats}
\small
\setlength{\tabcolsep}{4pt}
\begin{tabularx}{\textwidth}{@{}>{\raggedright\arraybackslash}p{2.9cm}>{\raggedright\arraybackslash}X>{\raggedright\arraybackslash}p{5.3cm}@{}}
\toprule
Statistic & Definition & Transformation\\
\midrule
Per-36 rates: PTS, AST, ORB, DRB, STL, BLK, TOV & points, assists, offensive and defensive rebounds, steals,
blocks and turnovers per 36 minutes & $\log\{36(\text{count}+0.5)/\text{minutes}\}$\\
\USG{} & usage rate: estimated share of the team's plays used by the player while on the floor & logit\\
\TSP{} & true shooting percentage: points$/\{2(\text{FGA}+0.44\,\text{FTA})\}$ & logit\\
3PAr & three-point attempt rate: share of field-goal attempts taken from three & $\log\{(\text{3PA}+0.5)/(\text{FGA}-\text{3PA}+0.5)\}$\\
FTr & free-throw rate: free-throw attempts per field-goal attempt & $\log\{(\text{FTA}+0.5)/(\text{FGA}+0.5)\}$\\
BPM & box plus-minus: estimated points per 100 possessions above a league-average player & none\\
\bottomrule
\end{tabularx}
\end{table}

\paragraph{Contract years.} The season ending in year $E$ is a contract year for players in the summer $E$ free-agent class (unrestricted or restricted, whatever followed) or holding an exercised or declined next-season option. Qualifying options are player, early-termination or mutual options, or team options outside a rookie-scale contract, since rookie-scale options are decided before the season. An option settled by an in-season extension does not count, whereas an exercised option still counts even if the player is later released from his contract (waived or bought out). Released players, however, are not in the free-agent class. Free-agent classes and options come from Hoops Rumors' tracker, lists and option posts \citep{hoopsrumors2026}, releases from Basketball-Reference's transaction pages \citep{basketballreference2025} and in-season extensions from the NBA's player-movement record \citep{nbamovement2026}.

\paragraph{Parameterization.} Each correlation matrix has the prior $\Rb_m=\mathbf L_m\mathbf L_m^\top$. To form $\mathbf L_m$, we take a unit-diagonal lower-triangular matrix with independent $\mathcal N(0,1)$ entries below the diagonal and scale its rows to unit length. NUTS samples all parameters on an unconstrained scale, leaving weight coefficients, role means, level shifts and minutes exponents untransformed. It samples role standard deviations on the log scale and each correlation matrix $\Rb_m$ through the below-diagonal entries that form $\mathbf L_m$.

\paragraph{Calibration of the margins.} The fitted margins are calibrated. We check them by the probability integral transform (PIT) of each observed statistic under its posterior predictive margin, averaged over 200 posterior draws. For every statistic, the central 90\% predictive intervals hold 90\% to 92\% of the estimation values and 89\% to 92\% of the held-out values. Within thirds of minutes and of height, coverage is 89\% to 94\%. Within each role, with every estimation season weighted by its posterior probability of the role, the role's own margins give 90\% intervals that hold at least 88\% of the values. The one exception is the star creators, a role of about 55 membership-weighted player-seasons, where coverage is 83\% for assists and 82\% for BPM.

\paragraph{Second stage.}\label{sec:second-stage} The Gaussian copula \eqref{eq:copula} cannot express tail dependence (Proposition~\ref{prop:tails} in Appendix~\ref{app:proofs}). Mixtures with copulas inside their components have been fitted for clustering \citep{kosmidis2016copula, sahin2022vine}. Here we examine within-role dependence in a second stage, in the spirit of inference functions for margins \citep{joe2014dependence}. Each role's pseudo-observations are its standardized residuals at the posterior mode mapped by $\Phi$. We choose pair copulas from the Gaussian, Student $t$, Clayton, Gumbel, Frank, Joe and BB1 families and their rotations by a Bayesian information criterion weighted by each player-season's posterior membership. On the six-role fit, an extended vine adds first-tree families that lower this criterion. It improves the criterion over the Gaussian vine among rim protectors (44.4), connectors (19.3), star creators (18.9) and skilled bigs (12.2). In contrast, the improvement is about 4 in perimeter scorers and floor spacers. The largest tail coefficient (0.48, upper tail) joins assists and turnovers among skilled bigs. Appendix~\ref{app:dependence} gives the selection rule, the copula correlations of each branch and the pair copulas of three trade-offs in every role.

\paragraph{Software.} We implement the model in Python with JAX, running NUTS in NumPyro \citep{phan2019numpyro}. Pair copulas and vines use pyvinecopulib \citep{nagler2025pyvinecopulib}. The comparison methods in Appendix~\ref{app:comparison} use scikit-learn \citep{pedregosa2011scikit} and SciPy.

%% file: sections/B_estimation.tex
\section{Estimation and Model Choice}\label{app:estimation}

\paragraph{Regrouping restarts against more starts.} Without regrouping restarts, Algorithm~\ref{alg:mode} ends
below the regrouped mode for every candidate structure in Section~\ref{sec:structures} (Table~\ref{tab:regrouping}).
The best of 16 starts agrees with that mode at an adjusted Rand index of only 0.23 to 0.55. The best of 128 starts
agrees at 0.28 to 0.55. On one core, 128 starts take 9 to 22 minutes, while 16 starts followed by regrouping take 1.5
to 17 minutes.

\begin{table}[tbp]
\centering
\caption{Mode search on the NBA data: $k$-means starts against regrouping restarts. The best of the first 16, 30 and 128 anchored $k$-means starts of Algorithm~\ref{alg:mode}, without the regrouping restarts: its log posterior below the mode that Algorithm~\ref{alg:mode} reaches from the first 16 starts, and the adjusted Rand index (ARI) between the classification of the best of 128 starts and that of the mode. Times on one core while other jobs ran on the same server; Table~\ref{tab:costs} times the mode search on an idle server.}\label{tab:regrouping}
\footnotesize
\begin{tabular}{@{}lrrrrrr@{}}
\toprule
& \multicolumn{3}{c}{Gap to the mode, best of} & ARI with & \multicolumn{2}{c}{Seconds}\\
\cmidrule(lr){2-4}\cmidrule(l){6-7}
Structure & 16 starts & 30 starts & 128 starts & the mode & 128 starts & Algorithm~\ref{alg:mode}\\
\midrule
\csname @@input\endcsname figures/regrouping_rows.tex
\bottomrule
\end{tabular}
\end{table}

\paragraph{Sampling and relabeling.} Starting at the mode $\hat\theta$ with a small jitter, the four chains of
Section~\ref{sec:inference} adapt the step size and a diagonal mass matrix during warm-up (target acceptance 0.8, maximum
tree depth 8). We relabel each draw by matching its branches to those of $\hat\theta$ with the Hungarian algorithm on the role means and then its roles within each branch. We re-express weight coefficients against the reference categories
and average the memberships \eqref{eq:membership} over 400 thinned draws (Algorithm~\ref{alg:sample}). After relabeling, the chains of the paper's
model converge in all 591 parameters with no divergent transitions (Table~\ref{tab:diagnostics}). Split $\hat R$ is at most 1.02, while bulk and tail
effective sample sizes are at least 219 and 720. For the log posterior, split $\hat R$ is 1.006 with effective sample
size 1,191. In these chains, 24\% of transitions reach the maximum tree depth, whereas none do in the refits below
with maximum depth 10.

\begin{algorithm}[tbp]
\caption{Posterior sampling and relabeling}\label{alg:sample}
\begin{algorithmic}[1]
\REQUIRE the mode $\hat\theta$ of Algorithm~\ref{alg:mode}
\FOR{chains $c=1,\dots,4$, in parallel}
  \STATE start at $\hat\theta$ with a small jitter; run NUTS on the unconstrained parameters: 1,000 warm-up
  iterations that adapt the step size and a diagonal mass matrix (target acceptance 0.8, maximum tree depth 8),
  then 1,000 retained draws
\ENDFOR
\STATE check convergence on quantities that do not depend on the labels: split $\hat R$ and effective sample sizes
of the log posterior and of the total log-likelihood
\FOR{every draw $\theta^{(t)}$}
  \STATE match its branches to those of $\hat\theta$ by the Hungarian algorithm on the role means, then its roles
  within each branch; permute $\theta^{(t)}$ accordingly, re-expressing the weight coefficients against the
  reference categories
\ENDFOR
\STATE check the convergence of every parameter of the relabeled draws; average the memberships
\eqref{eq:membership} over 400 thinned draws
\end{algorithmic}
\end{algorithm}

\begin{table}[tbp]
\centering
\caption{Convergence of the paper's model. The 3+2+1 model's 591 parameters after relabeling each draw to the mode (four chains of 1,000 retained draws): largest split $\hat R$ and smallest bulk and tail effective sample sizes in each block of parameters \citep{vehtari2021rank}. No transition diverged.}\label{tab:diagnostics}
\small
\begin{tabular}{lrrrr}
\toprule
Parameters & Number & Largest $\hat R$ & Smallest bulk ESS & Smallest tail ESS\\
\midrule
Branch weights & 6 & 1.008 & 537 & 1,174\\
Role weights & 15 & 1.004 & 900 & 1,707\\
Role means & 72 & 1.015 & 255 & 830\\
Role spreads & 72 & 1.022 & 219 & 720\\
Copula correlations (Cholesky factors) & 198 & 1.012 & 294 & 993\\
Minutes exponents & 12 & 1.003 & 728 & 1,827\\
Size and career shifts & 216 & 1.013 & 413 & 946\\
\midrule
All & 591 & 1.022 & 219 & 720\\
\bottomrule
\end{tabular}
\end{table}

\paragraph{Choosing the structure.} Section~\ref{sec:study} compares structures by WAIC among runs meeting a selection
rule that pairs convergence checks with the role-size conditions of Algorithm~\ref{alg:marginal}. Convergence requires
$\hat R\le1.05$ and effective sample size at least 100 for the log posterior. Every role must have posterior mean
share at least 3\% of player-seasons and fall below 1\% in at most 5\% of posterior draws. Standard errors of WAIC
differences sum pointwise differences over each player's seasons, treating the 569 players as independent.
Table~\ref{tab:waic} lists every value. Share thresholds up to 3.7\% select the bigs-split 3+2+1, while only 3.8\% and
3.9\% select 2+2+1. A 5\% threshold would exclude the star role and select 2+2+2.

\paragraph{Where the covariates belong.} By WAIC (Table~\ref{tab:waic}), career covariates belong in both margins and
role weights \citep{murphy2020moeclust}. The fit trails the paper's model by 206 (SE 35) with them in the margins only
and by 479 (59) without them. The run with career covariates in the role weights only fails the selection rule because
its chains do not converge ($\hat R$ of 3.00) and one role empties. With career covariates in the role weights, the fit
also trails by 378 (68) without size in the branch weights and by 656 (77) without it in the margins.
Appendix~\ref{app:comparison} scores covariate placements on the held-out season.

\begin{table}[tbp]
\centering
\caption{Posterior comparison of structures and covariate placements. Estimation seasons ($N=1{,}474$). Top: structures with size and the career covariates in the weights and the margins. Bottom: placements of the covariates in the paper's structure. $\Delta$elpd: paired WAIC difference in expected log predictive density against the paper's model (standard error over players; higher is better); ``Min.\ role'': smallest posterior mean share of a role; ``Empty'': share of draws in which some role holds less than 1\% of player-seasons. The run with the career covariates in the role weights only does not converge, so its WAIC is shown for completeness only.}\label{tab:waic}
\footnotesize
\setlength{\tabcolsep}{2.5pt}
\begin{tabularx}{\textwidth}{@{}>{\raggedright\arraybackslash\hangindent=2em}Xcccc rrrrr@{}}
\toprule
 & \multicolumn{2}{c}{Size} & \multicolumn{2}{c}{Career} & & & & & \\
\cmidrule(lr){2-3}\cmidrule(lr){4-5}
Model & weights & margins & weights & margins & WAIC & $\Delta$elpd (SE) & $\hat R$ & Min.\ role & Empty\\
\midrule
\multicolumn{10}{l}{\emph{Structures}}\\
\quad 3+2+1, bigs split (paper's model) & \checkmark & \checkmark & \checkmark & \checkmark & 27,795 & --- & 1.006 & 3.8\% & 0\%\\
\quad 2+2+1 & \checkmark & \checkmark & \checkmark & \checkmark & 27,911 & $-58$ (26) & 1.001 & 3.9\% & 0\%\\
\quad 3+2+1, guards split & \checkmark & \checkmark & \checkmark & \checkmark & 27,837 & $-21$ (50) & 1.014 & 1.8\% & 0.5\%\\
\quad 3+2+2 & \checkmark & \checkmark & \checkmark & \checkmark & 27,869 & $-37$ (37) & 1.161 & 3.9\% & 10\%\\
\quad 3+3+1 & \checkmark & \checkmark & \checkmark & \checkmark & 27,902 & $-53$ (35) & 2.753 & 3.8\% & 67\%\\
\quad 2+2+2 & \checkmark & \checkmark & \checkmark & \checkmark & 28,240 & $-223$ (45) & 1.023 & 7.0\% & 0\%\\
\quad 2+1+1 & \checkmark & \checkmark & \checkmark & \checkmark & 28,403 & $-304$ (67) & 1.750 & 4.1\% & 0\%\\
\quad Flat, $K=3$ & \multicolumn{4}{c}{one set of weights on size and career} & 28,768 & $-487$ (68) & 1.003 & 14.8\% & 0\%\\
\multicolumn{10}{l}{\emph{Covariate placement in the 3+2+1 structure}}\\
\quad Career in the margins only & \checkmark & \checkmark & & \checkmark & 28,207 & $-206$ (35) & 1.004 & 3.1\% & 0\%\\
\quad Career in role weights; size in margins only & & \checkmark & \checkmark & & 28,550 & $-378$ (68) & 1.002 & 5.0\% & 0\%\\
\quad Career in the role weights only & \checkmark & \checkmark & \checkmark & & 28,652 & $-429$ (98) & 2.996 & 0.2\% & 100\%\\
\quad No career covariates & \checkmark & \checkmark & & & 28,753 & $-479$ (59) & 1.002 & 3.1\% & 0\%\\
\quad Career in role weights; size in weights only & \checkmark & & \checkmark & & 29,107 & $-656$ (77) & 1.003 & 5.9\% & 0\%\\
\bottomrule
\end{tabularx}
\end{table}

\paragraph{Prior on the average role weights.} Refitting the paper's model with concentrations 1.5 and 4 (full search and NUTS) does not change it. Role shares move by at most 0.3 percentage points, and the star role stays among the
bigs (3.7\% and 3.8\% of player-seasons). Expected log predictive density changes by $-2.2$ and $+2.0$ units.

\paragraph{The parts of the marginal likelihood.} Removing or replacing any part of Algorithm~\ref{alg:marginal}
shifts the log Bayes factor of 3+2+1 over 2+2+1 from 8.6 (Table~\ref{tab:mlparts}). It becomes 38.7 without the prior's normalizing constant,
2.5 with relabeled copies counted as $\log c(s)$ instead of by their masses and 6.6 with the Laplace approximation
replacing bridge sampling. A warp built from the draws' covariance instead of the Hessian gives 19.9. It spreads the
six split estimates over 14.4 and 17.3 log units in the bigs-split and 2+2+1 runs, against 1.7 and 0.5 for the
Hessian warp. BIC prefers 2+2+1 by 5.6.

\begin{table}[tbp]
\centering
\caption{The parts of the marginal likelihood. The bigs-split 3+2+1 run against 2+2+1 on the estimation seasons, with one part of Algorithm~\ref{alg:marginal} removed or replaced.}\label{tab:mlparts}
\footnotesize
\begin{tabular}{@{}lr@{}}
\toprule
Computation & Log Bayes factor of 3+2+1 over 2+2+1\\
\midrule
As in Algorithm~\ref{alg:marginal} & 8.6\\
Without the prior's normalizing constant & 38.7\\
Relabeled copies counted as $\log c(s)$ & 2.5\\
Laplace approximation in place of bridge sampling & 6.6\\
Warp from the draws' covariance, not the Hessian & 19.9\\
$-$BIC$/2$ in place of the log marginal likelihood & $-$5.6\\
\bottomrule
\end{tabular}
\end{table}

\begin{figure}[tbp]
\centering
\includegraphics{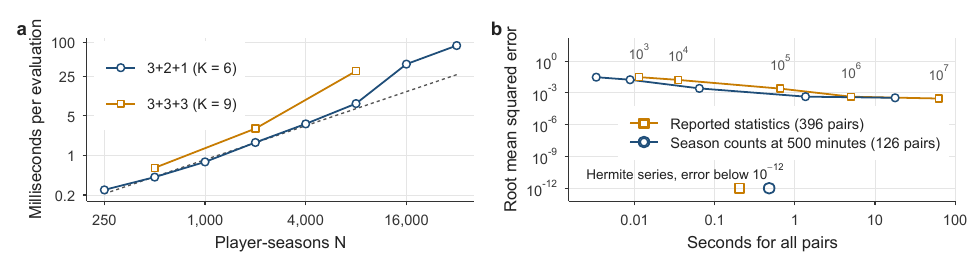}
\caption{Cost of the posterior computation. One core of the server. (a) Milliseconds per evaluation of the log posterior with its gradient against the number of player-seasons, resampled from the estimation seasons, for $K=6$ and $K=9$ roles; the dashed line has slope one. (b) Root mean squared error against seconds for the Pearson correlations of all within-role pairs, by Monte Carlo with $10^3$ to $10^7$ draws per pair and by the Hermite series of Proposition~\ref{prop:exact} (certified error below $10^{-12}$).}\label{fig:cost}
\end{figure}

\paragraph{Computational cost.} Figure~\ref{fig:cost} shows how the costs of Table~\ref{tab:costs} scale. The time for
one log-posterior and gradient evaluation grows linearly in the number of player-seasons up to 8,000, beyond which the
arrays outgrow the processor's cache. In the number of statistics, this time grows close to quadratically above a
fixed overhead of about 0.5 ms (0.53 ms for $d=2$, 1.16 ms for $d=12$). In panel b, the Hermite series of
Proposition~\ref{prop:exact} gives every reported-scale correlation within $10^{-12}$ in 0.20 s, while Monte Carlo
needs $10^7$ draws per pair and 62 s for an error of $3\times10^{-4}$.

%% file: sections/H_proofs.tex
\section{Proofs and Further Results}\label{app:proofs}

\paragraph{Proof of Proposition~\ref{prop:exact}.} (a) Kendall's $\tau$ and Spearman's $\rho_S$ are invariant under
increasing maps of either coordinate, and for a bivariate normal pair with correlation $r$ they equal
$\frac2\pi\arcsin r$ and $\frac6\pi\arcsin\frac r2$ \citep{kruskal1958ordinal}.

(b) Mehler's expansion of the bivariate normal density in Hermite polynomials gives
\[
\operatorname{Cov}\{g(Z_1),h(Z_2)\}=\sum_{n\ge1}r^na_nb_n,
\]
and Parseval's identity gives $\sum_{n\ge1}a_n^2=\sigma_g^2$
and $\sum_{n\ge1}b_n^2=\sigma_h^2$. With $\alpha_n=a_n/\sigma_g$ and $\beta_n=b_n/\sigma_h$, the Cauchy--Schwarz
inequality gives $|\rho_P(r)|=|\sum_nr^n\alpha_n\beta_n|\le|r|\sum_n|\alpha_n\beta_n|\le|r|$, the maximal-correlation
property of the normal distribution \citep{gebelein1941statistische, lancaster1957some}. For increasing $g$ and $h$,
$\partial_r\EE\{g(Z_1)h(Z_2)\}=\EE\{g'(Z_1)h'(Z_2)\}\ge0$ \citep{plackett1954reduction}, with distributional derivatives
for step functions, so $\rho_P$ is nondecreasing. The same inequality applied to the tail of the series gives the
truncation bound
\[
\Bigl|\sum_{n>N}r^n\alpha_n\beta_n\Bigr|\le|r|^{N+1}\Bigl(\sum_{n>N}\alpha_n^2\Bigr)^{1/2}
\Bigl(\sum_{n>N}\beta_n^2\Bigr)^{1/2},\qquad \sum_{n>N}\alpha_n^2=1-\sum_{n\le N}a_n^2/\sigma_g^2.
\]

(c) $C=\sum_{q\ge1}\mathbf 1\{\exp(\mu+sZ)\ge q\}=\sum_{q\ge1}\mathbf 1\{Z\ge c_q\}$, and
$\int_c^\infty\mathrm{He}_n(z)\varphi(z)\,dz=\varphi(c)\mathrm{He}_{n-1}(c)$ for $n\ge1$.

(d) The law of total covariance, first over the roles given the player-season and then over player-seasons.
\hfill$\square$

\paragraph{Proof of Proposition~\ref{prop:local}.} Within a class the statistics are independent, so every measure of
dependence between two of them is zero. Given $\mathbf x$, the law of total covariance splits the covariance into
$\sum_gw_g(\mathbf x)\mathbf D_g(\mathbf x)$, which is diagonal and positive semidefinite, and
$\sum_gw_g(\mathbf x)\mathbf d_g\mathbf d_g^\top$, where $\mathbf d_g$ is the deviation of class $g$'s mean from the
overall mean. Because $\sum_gw_g(\mathbf x)\mathbf d_g=\mathbf 0$, the second part has rank at most the number of
classes with positive weight minus one. Let the minimum rank $\operatorname{mr}(\bSigma)$ be the smallest rank of
$\bSigma-\mathbf D$ over diagonal $\mathbf D\succeq0$ with $\bSigma-\mathbf D\succeq0$. Reproducing $\bSigma_\ell$
requires $\bSigma_\ell=\mathbf D+\mathbf B$ in this form, so the number of classes is at least
$1+\operatorname{mr}(\bSigma_\ell)$. The smallest rank of
$\bSigma-\mathbf D$ over all real diagonal $\mathbf D$ is at most $\operatorname{mr}(\bSigma)$, and for almost every
$d\times d$ covariance matrix it is at least Ledermann's bound $\phi(d)=\{2d+1-(8d+1)^{1/2}\}/2$
\citep{ledermann1937rank, shapiro1982rank}. For $d=12$, $\phi(12)=7.58$, so $\operatorname{mr}\ge8$ and at least 9 classes are needed. Scaling by the
minutes preserves the minimum rank: $\operatorname{mr}(\Db_i\bSigma\Db_i)=\operatorname{mr}(\bSigma)$.
\hfill$\square$

\paragraph{Proof of Proposition~\ref{prop:process}.} (a) Within a class and given $\mathbf x$, the latent pair
$(c_{gj}+U+\varepsilon_j,\,c_{gj'}+U+\varepsilon_{j'})$ is bivariate normal with covariance 1 and variances
$1+\sigma_j^2$ and $1+\sigma_{j'}^2$, so its correlation is $\alpha_j\alpha_{j'}$; a statistic that does not load
($\sigma_j\to\infty$) has $\alpha_j=0$, the boundary of the range. Kendall's $\tau$ and Spearman's $\rho_S$ are
invariant under the increasing $H_j$, so they are those of a bivariate normal pair with nonnegative correlation. The
product over three statistics is $\alpha_j^2\alpha_{j'}^2\alpha_{j''}^2\ge0$; in any one-factor model with loadings
$l_j$ of either sign it is $l_j^2l_{j'}^2l_{j''}^2\ge0$, so reversing the coding of a statistic does not change it.

(b) $Y_j=H_j\{\mu_g+\mathbf x^\top(\bbeta+\bgamma_j)+V_j\}$ with $V_j=U+\varepsilon_j\sim\mathcal N(0,1+\sigma_j^2)$
in every class, and $H_j$ is increasing.

(c) Given $\mathbf x$, every $Y_j$ is a nondecreasing function of $(\mu_G,U,\varepsilon_1,\dots,\varepsilon_d)$, where
$G$ is the class. These variables are independent, because the class depends on $\mathbf x$ only through its
probabilities. Independent variables are associated, and nondecreasing functions of associated variables are
associated \citep{esary1967association}. \hfill$\square$

With class-specific latent variances $\omega_g^2$ (the option \texttt{nwg = TRUE} of \texttt{multlcmm}), part (a) holds
with latent correlations $\omega_g^2\{(\omega_g^2+\sigma_j^2)(\omega_g^2+\sigma_{j'}^2)\}^{-1/2}$, while parts (b) and
(c) do not: normal distributions with different variances are not stochastically ordered.

\paragraph{Tail dependence.} The next result shows that a finite mixture has no tail dependence whenever each statistic
is a nondecreasing function of a Gaussian variable, with correlations below one. Because the copula mixture has this
form, the second stage of Appendix~\ref{app:details} examines the tails of each role with pair copulas
(Appendix~\ref{app:dependence}).

\begin{proposition}[Tails]\label{prop:tails}
Let each statistic be a nondecreasing function of its own coordinate of a Gaussian vector, with the functions and the
correlations allowed to differ by class and every correlation below one. Then the upper and lower tail-dependence
coefficients of every pair of statistics are zero within each class and in every finite mixture of the classes.
\end{proposition}

\paragraph{Proof of Proposition~\ref{prop:tails}.} Within a class this is the Gaussian case \citep{sibuya1960bivariate}.
For a finite mixture with class weights $\pi_c$, let $X_k=h_{ck}(Z_k)$ in class $c$, with $h_{ck}$ nondecreasing and
$\operatorname{corr}(Z_1,Z_2)=\rho_c<1$. Let $q_k$ be the mixture's $u$-quantile of $X_k$ and $p_{ck}=\PP(X_k>q_k\mid
c)$; because $\pi_cp_{ck}\le1-u$, $p_{ck}\to0$ as $u\to1$. The event $\{X_k>q_k\}$ is $\{Z_k>a_{ck}\}$ with
$\bar\Phi(a_{ck})=p_{ck}$, where $\bar\Phi=1-\Phi$. On the joint event, $(Z_1+Z_2)/2\sim\mathcal N\{0,(1+\rho_c)/2\}$
exceeds $x_c=\min_ka_{ck}=\bar\Phi^{-1}(\max_kp_{ck})$. With $\kappa_c=\{2/(1+\rho_c)\}^{1/2}>1$ and
$\pi_c\bar\Phi(x_c)\le1-u$,
\[
\frac{\PP(X_1>q_1,\,X_2>q_2)}{1-u}\le\sum_c\frac{\bar\Phi(\kappa_cx_c)}{\bar\Phi(x_c)}.
\]
Every $x_c\to\infty$, and $\bar\Phi(\kappa x)/\bar\Phi(x)\to0$ for $\kappa>1$, so the upper coefficient is zero; the same
argument for $(-X_1,-X_2)$ gives the lower one. \hfill$\square$

Both conditions are needed: an equal mixture of a comonotone and an independent normal pair has upper coefficient
1/2, and a continuous scale mixture of normals such as the Student $t$ has positive coefficients.

\paragraph{Factor structures and Poisson log-normal layers.} Propositions~\ref{prop:factors} and~\ref{prop:poisson}
cover two further models that induce dependence through latent Gaussian variables.

\begin{proposition}[Factor structures]\label{prop:factors}
A within-class covariance $\bLambda\bLambda^\top+\boldsymbol\Psi$ with $q$ factors and diagonal $\boldsymbol\Psi$
reproduces only a set of $d\times d$ correlation matrices of Lebesgue measure zero when $q<\phi(d)$; for $d=12$, every
role needs $q\ge8$.
\end{proposition}

\noindent This dimension count underlies Proposition~\ref{prop:local} \citep{ledermann1937rank, shapiro1982rank}, where
$\phi(d)$ is Ledermann's bound from its proof.

\begin{proposition}[Poisson log-normal layers]\label{prop:poisson}
If $Y_k\mid\Lambda_k\sim\mathrm{Poisson}(\Lambda_k)$ with $\log\boldsymbol\Lambda\sim\mathcal N(\bmu,\bSigma)$, the
correlation of $Y_j$ and $Y_k$ is $(e^{\sigma_{jk}}-1)m_jm_k/(v_jv_k)^{1/2}$, with $m_k=e^{\mu_k+\sigma_{kk}/2}$ and
$v_k=m_k+m_k^2(e^{\sigma_{kk}}-1)$ \citep{aitchison1989multivariate}. It is smaller in magnitude than the latent
correlation, is bounded below by $-e^{-s}$ when both latent variances equal $s$, and changes with the means.
\end{proposition}

\noindent Covariate effects on the means of a Poisson log-normal layer therefore change its dependence, whereas the
copula mixture's rank correlations do not depend on the covariates (Proposition~\ref{prop:exact}(a)).

%% file: sections/G_dependence.tex
\section{Dependence within Roles}\label{app:dependence}

\begin{figure}[tbp]
\centering
\includegraphics{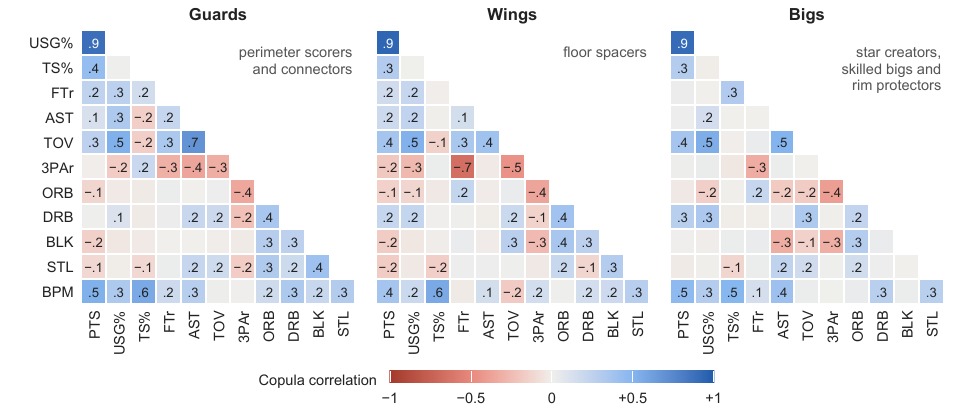}
\caption{Copula correlations within each branch. Posterior mean correlation of each pair of transformed statistics within a role of the branch, after the size and career shifts and the minutes scaling of the spreads (the roles of a branch share one matrix), over 200 posterior draws. Values are printed where the 95\% interval excludes zero and $|r|\ge0.1$, and the other cells are faded toward grey; blue is positive and red negative.}\label{fig:correlations}
\end{figure}

\paragraph{Correlations of the fitted copulas.} The three branches have distinct copula correlation matrices, each
shared by the roles in that branch (Figure~\ref{fig:correlations}). Points and usage correlate at 0.89 to 0.94 in
every branch. Assists and turnovers correlate at 0.69 among the guards, against 0.39 on the wings and 0.51 among the
bigs. Three-point and free-throw rates have correlation $-0.66$ on the wings, compared with about $-0.3$ in the other
two branches. Steals and blocks correlate at 0.40 among the guards and 0.30 on the wings, but not among the bigs
(0.01). Usage and
true shooting are nearly uncorrelated in every branch ($-0.05$ to 0.03).

\paragraph{Selection in the second stage.} To examine departures from the Gaussian copula, the second stage of
Appendix~\ref{app:details} uses pseudo-observations from the posterior-mode role margins, weighted by posterior
memberships. For role $\ell$, these are $u_{i\ell j}=\Phi(r_{i\ell j})$, where
$r_{i\ell j}=(y_{ij}-\hat\eta_{i\ell j})/(\hat\sigma_{\ell j}e^{-\hat\alpha_je_i})$ is the standardized residual of
statistic $j$ under the role's margin \eqref{eq:margin}. For each role, we fit a copula density $c(\cdot;\vartheta)$ by
maximizing the membership-weighted log-likelihood $\sum_i\hat w_{i\ell}\log c(\mathbf u_{i\ell};\vartheta)$, where
$\hat w_{i\ell}$ is the posterior membership. We compare families using the weighted Bayesian information criterion
\begin{equation}\label{eq:weighted-bic}
\mathrm{BIC}_\ell=-2\sum_{i=1}^{N}\hat w_{i\ell}\log c(\mathbf u_{i\ell};\hat\vartheta)
+p_\vartheta\log\sum_{i=1}^{N}\hat w_{i\ell},
\end{equation}
where $p_\vartheta$ is the number of copula parameters. The effective sample size of a role is
$\sum_i\hat w_{i\ell}$. Counting every player-season with positive weight would overstate the evidence and select
heavy-tailed families for Gaussian data. We fit asymmetric families in the two rotations matching the sign of the
dependence. Closed-form tail coefficients are zero for the Gaussian and Frank copulas; for the $t$ copula they equal
$2t_{\nu+1}\{-\sqrt{(\nu+1)(1-\rho)/(1+\rho)}\}$ in both diagonal corners and the same expression with $-\rho$ in the
off-diagonal corners. For the remaining families, they are $2^{-1/\theta}$ (lower) for Clayton and $2-2^{1/\theta}$ (upper) for
Gumbel and Joe, while BB1 gives $(2^{-1/(\theta\delta)}, 2-2^{1/\delta})$, with rotations moving the corners.
Intervals for Kendall's $\tau$ and the tail coefficients come from resampling players over 200 bootstrap replicates,
re-selecting the family each time. Support for a tail is the share of resamples whose selected copula has a tail
coefficient above 0.05 in that corner. For joint dependence, the extended vine \citep{aas2009pair,
dissmann2013selecting} starts from the Gaussian vine and scans first-tree edges in order of their best family's BIC
gain. That family enters whenever, with all parameters refitted, it lowers the BIC of the whole vine, so the Gaussian
vine is a special case.

\begin{figure}[tbp]
\centering
\includegraphics{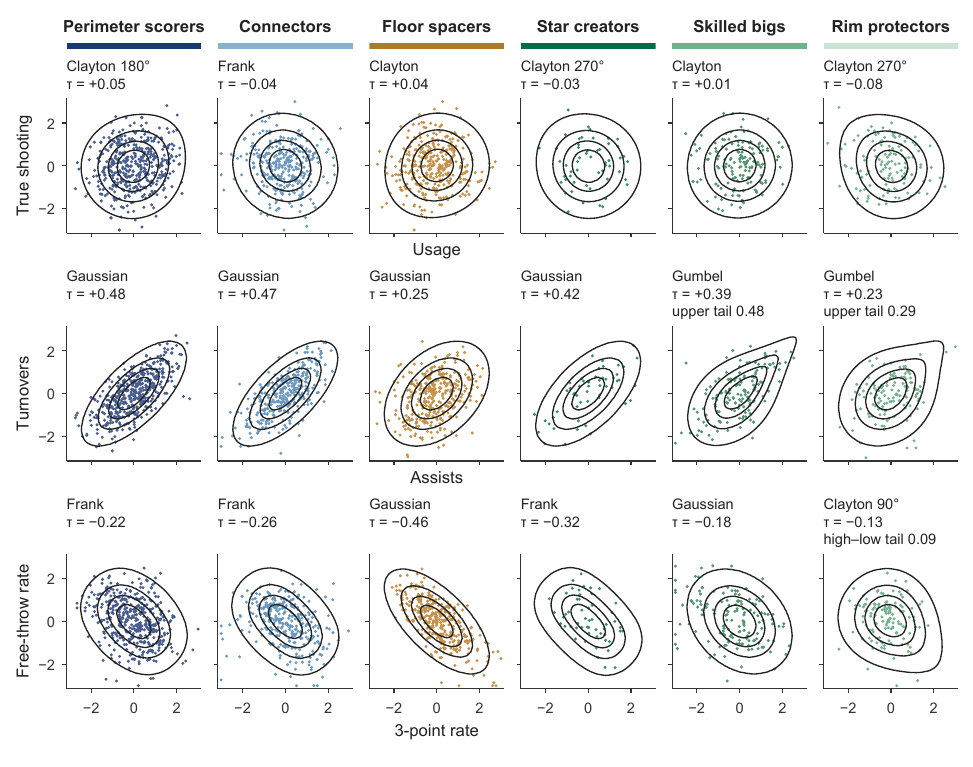}
\caption{Pair copulas within roles. Dots are the members of each role (membership at least 0.5) on the normal-score scale of the fitted margins, with the few beyond $\pm3$ drawn at the edge; contours are the density of the pair copula selected by weighted BIC, drawn at the boundaries of its highest-density regions of probability 25\%, 50\%, 75\% and 95\% and labeled with its family, its rotation in degrees where it has one, and Kendall's $\tau$. Where $\tau$ is near zero every family is close to independence, so the selected family matters little.}\label{fig:copulas}
\end{figure}

\paragraph{Pair copulas.} Of three within-role trade-offs, only assists and turnovers show a clear tail, among skilled
bigs and rim protectors; usage and true shooting are nearly unrelated, and three-point and free-throw rates trade off
(Table~\ref{tab:copulas}, Figure~\ref{fig:copulas}). These copulas describe variation across player-seasons within a
role, not within-player changes as usage varies. Reported tails are read against the spurious tails that the selection
produces in simulation, on 1\% to 28\% of Gaussian control edges (Appendix~\ref{app:simulation}). Whether using more possessions lowers shooting
efficiency is a long-standing question in basketball analytics \citep{oliver2004basketball, skinner2010price,
goldman2011allocative}. Usage and true shooting are unrelated league-wide (Kendall's $\tau=-0.03$) and stay nearly so
within every role once role, size, career and minutes are accounted for ($\tau$ from $-0.08$ to 0.05). Perimeter
scorers keep a slightly positive relation (0.05 [0.02, 0.10]), and only among rim protectors does higher usage go with
slightly lower efficiency ($-0.08$ [$-0.17$, $-0.01$]). No role shows a tail where the highest-usage players keep or lose efficiency.
Assists and turnovers rise together in every role ($\tau=0.23$ to 0.48). Among skilled bigs and rim protectors, Gumbel
copulas place this dependence in the upper tail (tail coefficients 0.48 and 0.29, supported in 152 and 162 of 200
resamples). Their heaviest passers thus tend to be their heaviest turnover makers as well. At the same $\tau$ (0.39), a Gaussian copula
would understate joint extremes. When a skilled big's assists exceed the 0.99 quantile, his turnovers do too with
probability 0.48 under the fitted Gumbel copula and 0.17 under the Gaussian. Three-point and free-throw rates trade
off in every role ($\tau=-0.13$ to $-0.46$, against $-0.44$ league-wide). Among rim protectors, those who take the
most threes may draw the fewest fouls, though the evidence for this tail is weak (rotated Clayton copula, tail
coefficient 0.09, supported in 108 of 200 resamples).

\begin{table}[tbp]
\centering
\caption{Pair copulas of three trade-offs. Kendall's $\tau$ of the pair copula selected by weighted BIC \eqref{eq:weighted-bic}, with a 95\% player-bootstrap interval, and the tail coefficient where the selected family has one above 0.05 (UU: both high; HL: first high, second low), with the number of the 200 bootstrap resamples that support a tail in that corner, printed under the $\tau$ of the pair.}\label{tab:copulas}
\small
\setlength{\tabcolsep}{4pt}
\begin{tabularx}{\textwidth}{@{}>{\raggedright\arraybackslash}p{2.9cm}*{3}{>{\raggedright\arraybackslash}X}@{}}
\toprule
Role & \USG{} -- \TSP & AST/36 -- TOV/36 & 3PAr -- FTr\\
\midrule
\csname @@input\endcsname figures/copulas_rows.tex
\bottomrule
\end{tabularx}
\end{table}

\paragraph{Joint copulas.} Beyond individual pairs, joint dependence departs clearly from the Gaussian copula in four
of the six roles (Appendix~\ref{app:details}). Among rim protectors, the extended vine adds seven first-tree families.
Three capture upper tails: assists and turnovers (0.29), offensive and defensive rebounds (0.39) and points and BPM
(0.35). Four other edges take Frank copulas, which concentrate dependence in the middle of the distribution. Among
connectors, a single Frank copula between free-throw and three-point rates improves the criterion by 19.3. Among star
creators, the six added families rest on about 55 membership-weighted player-seasons. Box-score accounting identities
explain much of the Gaussian core. Within every role, with player-seasons weighted by their memberships, points and
usage are almost exact linear functions of the other transformed statistics ($R^2$ between 0.98 and 0.99). This is
because points equal twice
the product of true shooting and shooting possessions, and usage counts those possessions plus turnovers. BPM, a
regression on the box score, follows the other statistics less closely ($R^2$ 0.73 to 0.95).

\FloatBarrier

%% file: sections/C_simulation.tex
\section{Simulation Study}\label{app:simulation}

\paragraph{Design.} Each replicate of the Section~\ref{sec:costs} simulation study resamples covariates (size, career, minutes) from the panel for training and test sets of $N=1{,}500$ player-seasons each. In the first three scenarios, we write each role's Gaussian copula as a Gaussian R-vine and replace two first-tree edges, where they occur, preserving Kendall's $\tau$. The edge between assists and turnovers becomes a Gumbel copula (upper tail, coefficient 0.33 to 0.58). The edge between three-point and free-throw rate becomes a 90-degree rotated Clayton copula (off-diagonal corner tail, 0.30 to 0.66 in the four roles where it occurs). We fit the comparison methods of Appendix~\ref{app:comparison} and the six ablations (using Algorithm~\ref{alg:mode}) to the training set and score them on the test set at one fitted value. In the first two scenarios, every replicate also runs the full procedure: 16 penalized-likelihood starts with regrouping restarts, mode alignment to the truth and two NUTS chains of 500 warm-up and 500 retained iterations. It then obtains memberships from 100 draws and runs the second-stage copula analysis.

\paragraph{Results of the full procedure.} In these two scenarios, the chains converge in every replicate ($\hat R\le1.05$; Table~\ref{tab:sim}). Classification with the true parameters gives an ARI of 0.75 as fitted and 0.94 with separated roles. Estimated roles reach median ARIs of 0.72 and 0.93; branches reach 0.77 and 0.95. The 95\% intervals for the weight and level-shift coefficients cover the truth in 87\% to 97\% of replicates. The second stage detects tails on 80\% to 88\% of injected edges. Bias is at most 0.01 in $\tau$ and 0.04 to 0.09 downward in the tail coefficient. The second stage also flags spurious tails on 1\% to 28\% of Gaussian control edges, most often between turnovers and usage. The extended vine includes 62\% to 83\% of injected edges and at most 17\% of control edges.

\begin{table}[tbp]
\centering
\caption{Simulation study: the full procedure. Fifty replicates per scenario, each with 1,500 player-seasons, from the paper's model at its posterior mode (as fitted) and with every role's spread multiplied by 0.6 (separated). ARI: adjusted Rand index between the estimated and the true classifications, as a median with the 10th and 90th percentiles over replicates. Coverage: share of 95\% posterior intervals that hold the true coefficient. Tails: share of injected edges on which the second stage selects a family with a tail coefficient above 0.05 in the injected corner, and the mean estimated coefficient against the true one; the assists--turnovers edge is injected in all six roles and the three-point--free-throw edge in four. Spurious tails: share of the edges of three Gaussian control pairs, over replicates and roles, with a tail in any corner (range over the pairs). The last two rows give the share of edges that the extended vine takes in, for each injected pair and as a range over the control pairs.}\label{tab:sim}
\small
\begin{tabularx}{\textwidth}{@{}>{\raggedright\arraybackslash}Xcc@{}}
\toprule
 & As fitted & Separated \\
\midrule
\csname @@input\endcsname figures/simproc_rows.tex
\bottomrule
\end{tabularx}
\end{table}

\paragraph{Every method.} The reference rows of Table~\ref{tab:simall} show that roles carry the gain. One population with the model's covariates trails by 1.12 to 2.69 per player-season. Six $k$-means classes as fixed roles of the within-role model trail by 0.53 to 0.87.

\paragraph{Regrouping restarts.} Without regrouping restarts, $k$-means starts often end more than one unit of log posterior below the Algorithm~\ref{alg:mode} mode. Across the four scenarios, the best of the first 16 starts falls short in 82\%, 92\%, 80\% and 100\% of replicates, by 28 to 518 units on average. The best of 128 starts falls short in 48\% and 88\% of replicates as fitted and separated. Averaged over all replicates, these searches describe test sets worse by 0.02 to 0.37 per player-season.

\paragraph{Recovery of the structure.} We simulate twenty replicates from the paper's 3+2+1 model and twenty from the 2+2+1 fit (Section~\ref{sec:structures}), both as fitted and with the same injected tails, each with 1,500 player-seasons. Each replicate runs Algorithms~\ref{alg:mode} and~\ref{alg:marginal} with the Appendix~\ref{app:estimation} sampler (four chains of 500 warm-up and 500 retained iterations) for 2+1+1, 2+2+1, 3+2+2 and 3+2+1 from both orders of its branches. The posterior over structures picks the true structure in all 20 replicates from either truth, with mean posterior probability 1.00 (Table~\ref{tab:recovery}). So do WAIC with the selection rule, BIC at the modes and the three variants of Algorithm~\ref{alg:marginal} in Section~\ref{sec:structures}. Without the role-size conditions, the posterior picks the true structure in 1 of 20 replicates from 3+2+1 and none of 20 from 2+2+1. Runs of overfitted structures empty a role in nearly every draw, so their six bridge estimates spread over hundreds to thousands of log units. For the true structures, these estimates lie within 0.4 log units of each other in nine replicates of ten.

\begin{table}[tbp]
\centering
\caption{Simulation study: every method. Means over 50 replicates per scenario. $\Delta$: held-out log density per player-season minus the two-tier model's; ARI: adjusted Rand index of the method's classes with the true roles on the training sets.}\label{tab:simall}
\scriptsize
\setlength{\tabcolsep}{3.5pt}
\begin{tabular}{@{}lrrrrrrrr@{}}
\toprule
& \multicolumn{2}{c}{As fitted} & \multicolumn{2}{c}{Separated} & \multicolumn{2}{c}{No shifts}
& \multicolumn{2}{c}{Independent}\\
\cmidrule(lr){2-3}\cmidrule(lr){4-5}\cmidrule(lr){6-7}\cmidrule(l){8-9}
Method & $\Delta$ & ARI & $\Delta$ & ARI & $\Delta$ & ARI & $\Delta$ & ARI\\
\midrule
\csname @@input\endcsname figures/simulation_rows.tex
\bottomrule
\end{tabular}
\end{table}

\begin{table}[tbp]
\centering
\caption{Recovery of the structure. Twenty replicates per true structure, each with 1,500 player-seasons, and five candidate runs per replicate (2+1+1, 2+2+1, 3+2+2 and 3+2+1 from both orders of its branches): the share of replicates in which each criterion picks the true structure.}\label{tab:recovery}
\footnotesize
\begin{tabular}{@{}lrr@{}}
\toprule
& \multicolumn{2}{c}{True structure}\\
\cmidrule(l){2-3}
Criterion & 2+2+1 & 3+2+1\\
\midrule
\csname @@input\endcsname figures/recovery_rows.tex
\bottomrule
\end{tabular}
\end{table}

\FloatBarrier

%% file: sections/D_comparison.tex
\section{The Held-Out Comparison}\label{app:comparison}

\paragraph{Comparison design.} The comparison of Section~\ref{sec:comparison} refits nine published clusterings to our twelve statistics (Table~\ref{tab:methods}). The $k$-means rows use the five, seven and nine classes of \citet{piette2010scoring}, \citet{gong2024estimating} and \citet{penner2025player}. Fuzzy $c$-means uses the eleven archetypes of \citet{south2025basketball}, and archetypal analysis uses the four archetypes of \citet{eugster2012performance}. The Gaussian mixtures follow \citet{lutz2012cluster} and, with height included, \citet{kalman2020lineup}, choosing the component count and covariance structure by BIC on our data. We also fit both at their published component counts. \citet{zhang2018clustering} classify players by height, weight and experience alone. The model of \citet{liu2026dirichlet} is a mixture of $t$ copulas with gamma margins. To fit the 1,474 player-seasons in reasonable time, we estimate it by maximum likelihood rather than their Dirichlet-process sampler. These rows test the published methods on new inputs, not the published taxonomies themselves. Four reference rows complete the comparison. Two use the within-role model of \eqref{eq:within-role}, with either the six $k$-means classes as fixed roles (matching our model's count) or a single role. The other two are a Gaussian mixture of the statistics and all covariates, and a single Gaussian without covariates or minutes. The latent process mixture of Section~\ref{sec:latent} uses \texttt{multlcmm} with linear links and two classes chosen by BIC. It places size and career covariates in both the latent process and class probabilities and is scored given them.

\begin{table}[tbp]
\centering
\caption{The published methods. Original inputs, method and number of classes as published, and the reproduction on our twelve statistics.}\label{tab:methods}
\small
\setlength{\tabcolsep}{3pt}
\begin{tabularx}{\textwidth}{>{\raggedright\arraybackslash}p{2.6cm}>{\raggedright\arraybackslash}X>{\raggedright\arraybackslash}p{3.9cm}>{\raggedright\arraybackslash}p{3.5cm}}
\toprule
Study & Original inputs & Method, classes & Reproduction\\
\midrule
\citet{piette2010scoring} & shot-distance distributions from play-by-play, 2004--05 to 2006--07 & $k$-means, 5
(to match the positions) & $k$-means, $K=5$\\
\citet{gong2024estimating} & shares of 10 play types, 2015--16 to 2021--22 & fuzzy $k$-means with $k$-means++
starts, 7 offensive positions (elbow and domain knowledge) & $k$-means, $K=7$\\
\citet{penner2025player} & 13 per-48 box-score statistics, z-scored, 110 leagues, 2018--19 & $k$-means, 9
(elbow) & $k$-means, $K=9$\\
\citet{south2025basketball} & NBA, 2016--17 to 2018--19 (inputs not given in the open abstract) & fuzzy $k$-means,
11 archetypes & fuzzy $c$-means, $K=11$\\
\citet{eugster2012performance} & 19 season totals, 2009--10 & archetypal analysis, 4 (residual elbow) &
archetypal analysis, $K=4$\\
\citet{lutz2012cluster} & 14 z-scored rate and shot-zone statistics, 2010--11; no height & Gaussian mixture, 10
(BIC) & Gaussian mixture, BIC ($K=3$); and $K=10$\\
\citet{kalman2020lineup} & 23 scaled statistics including height, pooled seasons 2009 to 2018 & Gaussian mixture, 9
(BIC, EEE) & mixture with height, BIC ($K=3$); and $K=9$, EEE\\
\citet{zhang2018clustering} & height, weight and experience, 2015--16 & two-step clustering, 5 (BIC) & mixture
of height, weight, years, BIC ($K=3$)\\
\citet{liu2026dirichlet} & 12 advanced statistics and age, z-scored and shifted, 2021--22 to 2023--24 &
Dirichlet-process $t$-copula mixture with gamma margins, posterior mode $K=4$ & finite $t$-copula mixture by EM,
BIC ($K=3$)\\
\bottomrule
\end{tabularx}
\end{table}

\paragraph{Fitting the latent process mixture.} The grid search of \texttt{multlcmm} \citep{proustlima2017estimation} stalls at boundary maxima. A one-class fit stopped after 500 iterations (51 minutes on 16 cores), 158 log-likelihood units below the maximum. We instead maximized the same likelihood with L-BFGS-B from 200 random starts and from splits of each class in the best fit with one fewer class. We confirmed every maximum with two iterations of \texttt{multlcmm}, which moved its parameters by less than $10^{-6}$.

\paragraph{Scoring.} We score every method by its mean held-out log density of the standardized transformed statistics $\yb_i$ of Section~\ref{sec:data}. All methods except the $t$-copula mixture operate on $\yb_i$, which are closer to normal than the reported statistics and so favor the Gaussian methods. Paired score differences over the held-out player-seasons have standard error $s_d/\sqrt{377}$, where $s_d$ is the standard deviation of the pointwise differences. Each method is scored at one fitted parameter value. We use maximum likelihood or least squares for the published methods and latent process mixture, penalized likelihood for the fixed-role models and the posterior mode for our two mixtures. Averaged over 1,000 posterior draws, the posterior predictive densities of our two mixtures score 0.11 (SE 0.02) and 0.05 (0.02) higher. For the open symbols of Figure~\ref{fig:comparison}, every method except the flat and $t$-copula mixtures is refitted and scored on the ten statistics excluding PTS/36 and BPM. Because starter share and minutes come from the same season, these scores evaluate a held-out conditional density of season statistics given covariates rather than a forecast. The listed positions are scored given each player's position, which no clustering knows in advance. Appendix~\ref{app:comparison-results} reports every score.

\paragraph{Forecasts and other seasons.} Two further comparisons score forecasts made with the previous season's covariates and fits to every four consecutive seasons of the fifteen-season panel scored on the next (Appendix~\ref{app:details}). Appendix~\ref{app:comparison-results} gives their design and results.

\paragraph{Partitions without a density.} To score partition methods that define no density, we use one Gaussian per class or fixed roles. For $k$-means (20 starts) and archetypal analysis, each class enters the mixture with its mean and covariance, weighted by its estimation-season share. Archetypal analysis uses the alternating constrained least-squares algorithm of \citet{cutler1994archetypal}, keeping the best of five starts. Fuzzy $c$-means (fuzzifier 2, started from $k$-means) weights each class's Gaussian mean and covariance by squared memberships. We reproduce \citet{gong2024estimating} with hard $k$-means, as in their open conference version. We keep fuzzy $c$-means for \citet{south2025basketball}, whose fuzzy memberships give each player a composition of archetypes.

\paragraph{Positions and fixed roles.} We score listed positions with one Gaussian per position, evaluated at each held-out player's listed position, and also build fixed-role baselines from the within-role model of \eqref{eq:within-role}. In those baselines, the positions or six $k$-means classes form a one-tier model with size and career shifts, minutes-dependent spreads and a copula per role, fitted with every role fixed. Positions are again scored at the listed position. Because a new player-season's $k$-means class is unknown, its held-out density mixes the roles by their estimation-season shares.

\paragraph{Gaussian mixtures.} We fit Gaussian mixtures by EM for 1 to 15 components and four covariance structures (unrestricted, common, diagonal and spherical; mclust models VVV, EEE, VVI and VII), selecting by BIC \citep{scrucca2016mclust}. When height is an input, we score the conditional density $p(\yb\mid h)=p(\yb,h)/p(h)$ so the mixture uses height as the two-tier model uses its covariates. Applying the same construction to all seven covariates gives the mixture of statistics and covariates in the reference rows. For published component counts, we fix $K$ and let BIC choose the structure (Lutz) or use the common covariance (Kalman and Bosch, EEE). The classes of \citet{zhang2018clustering} come from a mixture on standardized height, weight and years in the league, with $K$ from 1 to 10 and the structure chosen by BIC. Each held-out player-season is then scored by mixing the class Gaussians with the class probabilities given by its covariates.

\paragraph{The $t$-copula mixture with gamma margins.} For the $t$-copula mixture of \citet{liu2026dirichlet}, we z-score each reported statistic $v_{ij}$ with estimation-season mean $a_j$ and standard deviation $b_j$, then shift it to $x_{ij}=(v_{ij}-a_j)/b_j-c_j$ so its five-season minimum is 0.01. With a shift from estimation seasons alone, three 2025--26 player-seasons would fall outside the gamma support. Each component combines gamma margins with a $t$ copula having its own correlation matrix and degrees of freedom. In the EM M-step, we fit each component by inference functions for margins, using weighted gamma maximum likelihood for each margin. We then update the copula correlation by multivariate $t$ EM iterations on the $t$ scores of the probability integral transforms, with degrees of freedom on the grid $\{2,3,4,6,8,12,20,40,100\}$. We evaluate 1 to 8 components, each from two $k$-means starts, and BIC selects three. We carry the held-out density to the scale of $\yb_i$ via the Jacobian of both transformations. Writing $y_{ij}=\{T_j(v_{ij})-\bar t_j\}/s_j$, where $T_j$ is the map of Table~\ref{tab:stats} and $\bar t_j,s_j$ standardize it, gives $\log p(\yb_i)=\log p(\mathbf{x}_i)+\sum_j\{\log s_j-\log b_j-\log T_j'(v_{ij})\}$.

\paragraph{Nine statistics.} Column $\Delta_9$ of Table~\ref{tab:comparison} scores every fitted density except the latent process mixture on the nine statistics excluding PTS/36, \USG{} and BPM, marginalizing rather than refitting. For Gaussian classes, Gaussian mixtures and the roles of our two mixtures, we drop the omitted means and the corresponding rows and columns of each covariance matrix. Conditional mixtures drop those coordinates from the joint density of the statistics and covariates. The $t$-copula mixture keeps the gamma margins and sub-correlation of the nine statistics, because the margins of a $t$ copula are $t$ copulas with the same degrees of freedom.

\paragraph{Ablations.} We fit each ablation with Algorithm~\ref{alg:mode} and score it on 2025--26 like the comparison methods (Table~\ref{tab:ablations}). The model loses 2.79 per player-season (SE 0.12) under within-role independence and 0.85 (0.08) without size and career covariates. Keeping those covariates in the role weights only costs 0.43 (0.07), and in the margins only costs 0.18 (0.07). Using one tier loses 0.06 (0.07), and fitting a copula for every role loses 0.11 (0.06). The ablations also change the roles: their adjusted Rand index with the two-tier model is 0.22 to 0.54, and their smallest roles hold 3.6\% to 13.4\% of player-seasons.

\begin{table}[tbp]
\centering
\caption{Ablations of the two-tier model on the held-out season. Each ablation fitted to the estimation seasons with Algorithm~\ref{alg:mode}. $\Delta$: held-out log density per 2025--26 player-season minus that of the two-tier model (paired standard error); ARI: agreement of the most likely roles with the two-tier model's on the estimation seasons.}\label{tab:ablations}
\footnotesize
\begin{tabular}{@{}lrrr@{}}
\toprule
Ablation & $\Delta$ (SE) & ARI with the roles & Smallest role\\
\midrule
\csname @@input\endcsname figures/ablations_rows.tex
\bottomrule
\end{tabular}
\end{table}

\paragraph{Partition summaries.} From each estimation player-season's most likely class, we compute the adjusted Rand index (ARI) \citep{hubert1985comparing} with the listed positions and the share of height variance the classes explain. For split-half agreement, we refit each method, with the number of components fixed at its full-data value, to 2021--22 and 2022--23, and to 2023--24 and 2024--25, classify all player-seasons with both fits and report the ARI between the two classifications; the half fits of the two-tier model use the full procedure. Persistence is the share of pairs of consecutive seasons of the same player in which the most likely class is the same.

\FloatBarrier

%% file: sections/EC_comparison.tex
\section{Results of the Held-Out Comparison}\label{app:comparison-results}

\begin{table}[tbp]
\centering
\caption{Held-out comparison with every method. The two-tier model against the latent process mixture, the listed positions and published clusterings, fitted on 2021--22 to 2024--25 and scored on 2025--26 (377 player-seasons). Uses: information besides the twelve statistics (P listed position, S size, C career covariates, M minutes, H height, W weight, E experience). $\Delta$: mean difference in held-out log predictive density per player-season against the two-tier model, every method at one fitted parameter value (the posterior mode for our two mixtures), with paired standard error; $\Delta_9$: the same on the nine statistics other than PTS/36, \USG{} and BPM, from the marginal of each fitted density; $\Delta_{10}$: every method but the flat and $t$-copula mixtures refitted to the ten statistics other than PTS/36 and BPM and scored on them ($K$ is that of the twelve-statistic fit). ARI: adjusted Rand index with the listed positions; $\eta^2$: share of the variance of height explained by the classes, both on the estimation seasons. Split: ARI between the classifications of all player-seasons by fits to the first two and to the last two estimation seasons at the same $K$. Persist.: share of consecutive seasons of a player spent in the same class. ``Their $K$'': the number of classes of the original study. The latent process mixture is scored on the twelve statistics only and has no half fits.}\label{tab:comparison}
\footnotesize
\setlength{\tabcolsep}{3pt}
\begin{tabularx}{\textwidth}{@{}>{\raggedright\arraybackslash\hangindent=2em}Xlrrrrrrrr@{}}
\toprule
Method & Uses & $K$ & $\Delta$ (SE) & $\Delta_9$ (SE) & $\Delta_{10}$ (SE) & ARI & $\eta^2$ & Split & Persist.\\
\midrule
\csname @@input\endcsname figures/comparison_rows.tex
\bottomrule
\end{tabularx}
\end{table}

\paragraph{Held-out prediction.} The two-tier model scores higher than each competitor on 54\% to 85\% of the held-out
player-seasons (Table~\ref{tab:comparison} lists the values plotted in Figure~\ref{fig:comparison}). With one Gaussian
per position, the listed positions trail by 0.79. Both Gaussian mixtures score lower at their published component
counts than at the counts BIC selects on our data. The $t$-copula mixture chooses three components with 40 to 100
degrees of freedom, so its copulas stay close to Gaussian and it predicts like a Gaussian mixture. Classes of height,
weight and experience alone trail by 1.42, so size and experience do not reproduce the roles. A Gaussian mixture of the
statistics and all covariates, scored given the covariates, needs 12 components and still trails by 0.63. The latent
process mixture trails by 3.56, below the single Gaussian. Within each class, the statistics share one latent process,
so given the covariates their covariance has one common factor plus independent errors. That structure describes the
twelve statistics worse than an unrestricted covariance without covariates.

\paragraph{Where the gain comes from.} Roles and margins adjusted for size, career and minutes each contribute about
one log unit per player-season. Without roles, adjusting the margins adds 0.98, moving from one Gaussian to one
population. With plain margins, Gaussian-mixture roles add 1.03 over no roles, and with adjusted margins the two-tier
roles add 1.11 over one population. With both included, jointly estimating roles, weights and shifts adds 0.19 (SE
0.07) over the six $k$-means classes as fixed roles and 0.35 (0.11) over the listed positions. The roles improve on the
positions by separating high-scoring, high-impact players from role players at the same position. That advantage
concentrates in points, usage and BPM, which the other statistics largely determine within a role
(Appendix~\ref{app:dependence}). Scored on the nine other statistics, the lead over the listed positions shrinks to
0.08 (0.09), within sampling noise. The remaining 0.27 (0.06) of the 0.35 lead lies in points, usage and BPM given the
nine. On those nine statistics, the advantage over every published clustering holds (0.35 to 1.23), and the lead over
the $k$-means classes as fixed roles grows to 0.33 (0.06).

\paragraph{Statistic by statistic.} Table~\ref{tab:statistics} decomposes the twelve-statistic score of the fixed-role
comparisons by statistic. We evaluate each statistic's conditional log density $\log p(y_{j}\mid\yb_{-j})=\log
p(\yb)-\log p(\yb_{-j})$ given the other eleven, and its marginal log density $\log p(y_j)$, from the fitted densities
at the held-out covariates. Given the other eleven statistics, the estimated roles predict three-point rate, BPM,
points, true shooting and usage better than the positions, by 0.09 to 0.23. On the margins, the known position predicts
assists better by 0.10, defensive rebounds and turnovers by 0.05 and blocks by 0.04.

\begin{table}[tbp]
\centering
\caption{The held-out comparison statistic by statistic. Difference in held-out log density per player-season (2025--26) of the listed positions and of the six $k$-means classes, each used as fixed roles of the within-role model, against the two-tier model, with paired standard errors; negative values favor the two-tier model. ``Given the others'': the density of the statistic given the other eleven; ``Margin'': its density alone. Bottom: the twelve-statistic score and its split into the nine statistics other than PTS/36, \USG{} and BPM and those three given the nine.}\label{tab:statistics}
\small
\begin{tabular}{lrrrr}
\toprule
 & \multicolumn{2}{c}{Given the others} & \multicolumn{2}{c}{Margin}\\
\cmidrule(lr){2-3}\cmidrule(lr){4-5}
Statistic & Positions & $k$-means & Positions & $k$-means\\
\midrule
\csname @@input\endcsname figures/statistics_rows.tex
\bottomrule
\end{tabular}
\end{table}

\paragraph{Ten statistics, refitted.} We refit every method except the flat and $t$-copula mixtures to the ten
statistics other than PTS/36 and BPM using the same procedures. Column $\Delta_{10}$ of Table~\ref{tab:comparison}
reports scores on those ten (open symbols in Figure~\ref{fig:comparison}). We keep the paper's 3+2+1 structure for the
two-tier model, refitted by the full search. On these ten statistics, BIC would prefer 2+2+1 (32,109 against 32,179 for
3+2+1 and 32,227 for 2+2+2). The two-tier model leads every published clustering by 0.48 to 1.29, the six $k$-means
classes as fixed roles by 0.32 (0.07) and the positions as fixed roles by 0.03 (0.10), within one standard error. Its roles
agree with the twelve-statistic roles at an ARI of 0.37, and its two half fits agree at 0.22. Its star role, among the
bigs, holds 3.8\% of player-seasons at 30.6\% usage and 6\,ft 9.4\,in average height, including 96\% of the
twelve-statistic star-creator seasons.

\paragraph{Covariates known before the season.} To score a forecast, we fit on the 866 player-seasons of 2022--23 to
2024--25 whose previous season is in the panel and score on the 286 such seasons of 2025--26. The previous season's
starter share and log minutes replace current values in the weights, margins and spreads. Height, weight for height,
years in the league and the contract year are known before the season and stay unchanged. We fit each model twice on
these seasons, once with previous-season covariates and once with current-season covariates. The two-tier model uses
the full search, while the fixed-role models follow Appendix~\ref{app:comparison}. With previous-season covariates,
the two-tier model leads the positions as fixed roles by 0.20 (SE 0.16) and the six $k$-means classes by 0.06 (0.10).
With current-season covariates on the same seasons, those leads are 0.36 and 0.18.
The current season's starts and minutes are worth 0.20 per player-season to the two-tier model.

\begin{figure}[tbp]
\centering
\includegraphics{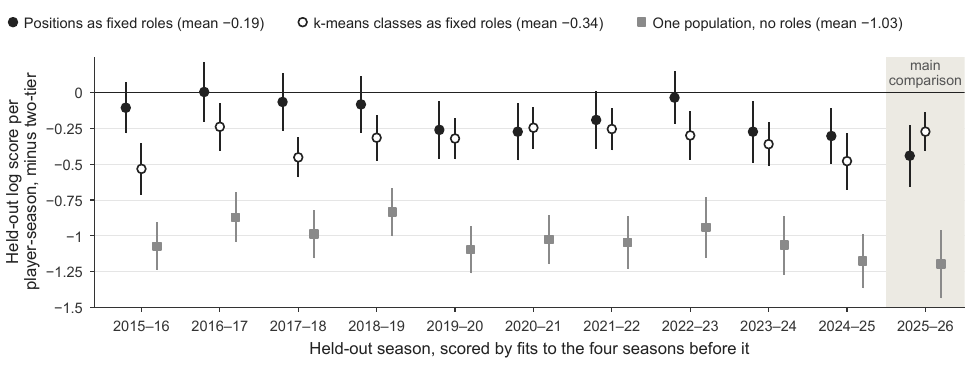}
\caption{One season ahead, 2015--16 to 2025--26. Difference in held-out log predictive density per player-season against the two-tier model (negative values favor it), with 95\% intervals from paired standard errors, for each season scored by models fitted to the four seasons before it on the fifteen-season panel, without contract data; the legend gives the mean per player-season over all eleven seasons. The shaded season is that of the main comparison (Figure~\ref{fig:comparison}), here refitted without the contract year.}\label{fig:rolling}
\end{figure}

\paragraph{Other seasons.} A single held-out season can favor one method by chance, so we repeat the comparison on the
fifteen-season panel of Appendix~\ref{app:details}, which lacks contract data. We fit on every four consecutive
seasons, standardizing statistics on those four, and score on the next season, 2015--16 to 2025--26. We compare the
3+2+1 two-tier model (full search, scored at the posterior mode), the within-role model with listed positions or six
$k$-means classes as fixed roles and the one-population model. Figure~\ref{fig:rolling} shows the eleven seasons (337
to 377 player-seasons each; 3,968 across 948 players in all). The two-tier model scores higher than the $k$-means
classes and one population in all eleven seasons and higher than positions in ten, by two standard errors in five. The
eleventh, 2016--17, is a tie ($+0.004$). Over the eleven seasons it leads positions by 0.19 per player-season (SE 0.04
over players), $k$-means classes by 0.34 (0.03) and one population by 1.03 (0.05). Standard errors of these averages sum
each player's differences over his held-out seasons. The 2025--26 season, scored by fits to the paper's estimation
seasons, gives the largest lead over positions. Without the contract year, the model leads the positions by 0.44 and one
population by 1.20, against 0.35 and 1.11 with it (Figure~\ref{fig:comparison}).

\begin{figure}[tbp]
\centering
\includegraphics{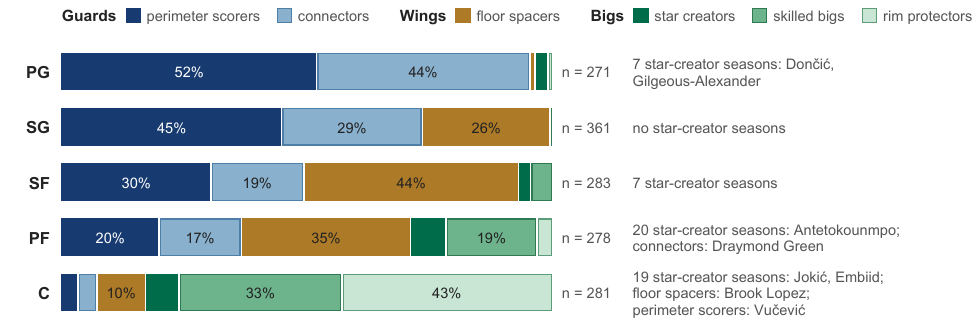}
\caption{Listed positions by most likely role. Each bar divides one listed position's player-seasons in the estimation seasons by most likely role, in the legend's order; shares of at least 5\% are labeled, except those of the star creators, whose counts are given on the right. Right of each bar: the position's number of player-seasons, its number of star-creator seasons, and players named in the less expected cells, each listed at that position in at least half of his estimation seasons.}\label{fig:positions}
\end{figure}

\paragraph{Roles and listed positions.} Listed positions spread across the roles (ARI 0.14;
Figure~\ref{fig:positions}). Point guards split between perimeter scorers (52\%) and connectors (44\%), while shooting
guards span perimeter scorers, connectors and floor spacers. Small and power forwards are most often floor spacers
(44\% and 35\%). Of center seasons, 43\% belong to rim protectors and 33\% to skilled bigs. Another 10\% are floor
spacers, Brook Lopez's among them, and four of the nine perimeter-scorer center seasons are Nikola Vu\v{c}evi\'c's.
Don\v{c}i\'c and Gilgeous-Alexander (point guards), Antetokounmpo (power forward) and Joki\'c and Embiid (centers) are
all star creators. So is LeBron James, listed as a center, a power forward and a small forward in different seasons.
Curry, Brunson and Haliburton, all listed point guards, are perimeter scorers in their highest-usage seasons. Height
sorts the branches without deciding them. One standard deviation of height multiplies the odds of the big over the
guard branch by $e^{3.13}=23$. The guard branch holds 98\% of player-seasons listed at 6\,ft 2\,in or shorter. Because
membership also depends on the statistics, it includes 47\% of those at 6\,ft 7\,in or 6\,ft 8\,in and half of listed
small forwards' seasons. The big branch holds 5.5\% of those at 6\,ft 5\,in or 6\,ft 6\,in, among them DeMar DeRozan,
Jimmy Butler, Gilgeous-Alexander and Zion Williamson.

\begin{figure}[tbp]
\centering
\includegraphics{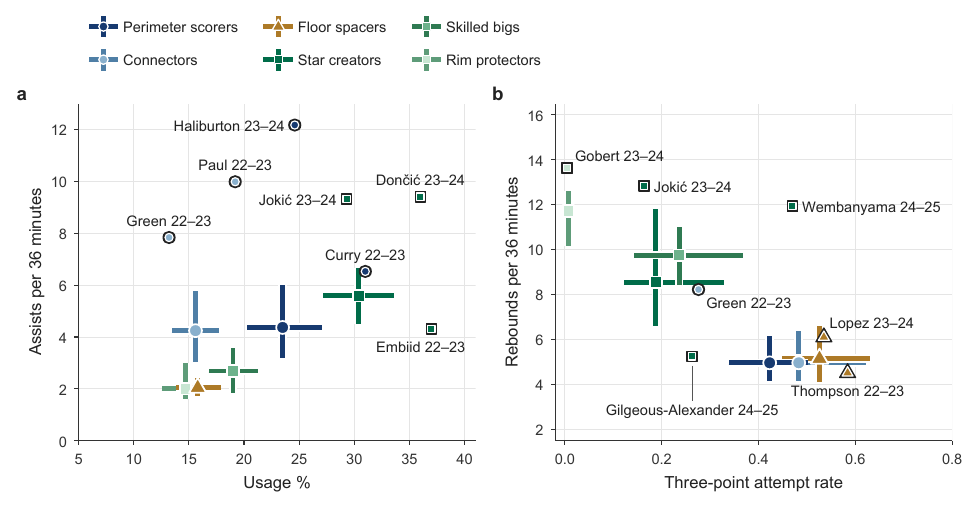}
\caption{The roles on four statistics. (a) Usage and assists; (b) three-point attempt rate and rebounds. Each cross is centered at a role's medians, and its bars span the middle half (25th to 75th percentiles) of the role's player-seasons on each axis, with every player-season given its most likely role (1,474 player-seasons, 2021--22 to 2024--25). Ringed markers are named player-seasons; color gives the most likely role and marker shape its branch. Assists and rebounds (offensive plus defensive) are per 36 minutes.}\label{fig:map}
\end{figure}

\paragraph{The roles on four statistics.} Figure~\ref{fig:map} places the roles on four familiar statistics. On usage
and assists (panel~a), the two guard roles differ in load rather than passing (medians 23.5\% and 15.6\% usage at 4.4
and 4.2 assists per 36 minutes). Star creators sit above both (30.4\% and 5.6). Floor spacers and rim protectors
coincide at low usage and about two assists. Three-point attempt rate and rebounding (panel~b) separate them. Floor
spacers have medians of 0.53 three-point attempts per field-goal attempt and 5.2 rebounds per 36 minutes, against 0.01
and 11.7 for rim protectors. Skilled bigs (0.24 and 9.8) and star creators (0.19 and 8.6) fall between them. Single
seasons can sit far from their role's cross: Wembanyama's 2024--25 star-creator season pairs a floor spacer's
three-point rate with a big's rebounding.

\paragraph{What the clusterings group together.} Clusterings of the statistics alone sort by size and load. With nine
$k$-means classes, Joki\'c, Don\v{c}i\'c, Gilgeous-Alexander, Antetokounmpo and James share a class of 5\% to 6\% of
each season with Curry and Haliburton. The Gaussian mixtures and $t$-copula mixture put all of them, with Brunson,
DeRozan, Sabonis and Edwards, into a class of about 30\% of the season. Because the two-tier model removes size from
the statistics before forming roles, it separates star creators (with a big's rebounding and free-throw rate) from
high-usage guards, who are perimeter scorers. Height still sorts the branches, by design: the guard branch averages
6\,ft 4.7\,in and holds half of listed small forwards' seasons (Figure~\ref{fig:positions}). The six roles explain 47\%
of the variance of height, within the range of the $k$-means classes (43\% to 50\%) and less than the positions (72\%).
That share exceeds the flat mixture (27\%) and six of the published rows (20\% to 35\%).

\paragraph{Reproducibility from half the data.} The roles are less reproducible from half the data than the $k$-means
classes. Fitted separately to the first two and last two estimation seasons, the two-tier model agrees with itself at
an ARI of 0.23. That agreement is close to the $t$-copula mixture's (0.21) and below that of $k$-means (0.49 to
0.72). Both
half fits choose the same branch sizes (one, two and three roles) and keep three roles among the bigs. They differ in
where the highest-usage role goes. The 2021--23 fit gives it its own branch (8.5\% of player-seasons, 29\% usage,
6\,ft 5.8\,in on average). The 2023--25 fit places it among the bigs, as the four seasons do (5.3\% of player-seasons,
29\% usage, 6\,ft 9.8\,in). The flat mixture, with three roles in a single tier, trails the two-tier model by only 0.23
(0.15 on the nine statistics) yet is far more reproducible (0.73, persistence 88\%). The two-tier model buys its finer
roles (the star creators and the splits of the guards and the bigs) at the cost of reproducibility.

\FloatBarrier

%% file: sections/E_additional.tex
\section{The Scouting Reports: Similarities and Back-Test}\label{app:additional}\label{sec:reports}

\paragraph{Similarities.} The reports of Section~\ref{sec:scouting} use two similarities between a young player's season $i$ and a veteran season $j$. Let $p_{ik}$ denote posterior role probabilities and $\delta_{ijk}$ the mean squared difference of the two seasons' whitened residuals under role $k$. We rank veteran comparables by how often, across draws, they are among the ten closest under the same-role similarity $100\sum_kp_{ik}p_{jk}e^{-\delta_{ijk}/2}/\sum_kp_{ik}^2$. Projections instead record the roles of the ten closest veteran seasons under the role-free similarity $100e^{-\bar\delta_{ij}/2}$, with $\bar\delta_{ij}=\sum_kp_{ik}\delta_{ijk}$.

\paragraph{Back-test.} The projections of Section~\ref{sec:scouting} all improve expected log score over a young player's current role probabilities. We score them against his posterior role probabilities next season (380 player-seasons of 227 players, 2021--22 to 2024--25) and in his last observed season at least two seasons later (253 of 155). With paired standard errors in parentheses, early-career transition rates gain 0.20 (0.05) next season and 0.42 (0.17) in the last. The closest veterans' roles gain 0.22 (0.05) and 0.53 (0.13). Weighting the current role and the veterans equally gains 0.26 (0.04) and 0.53 (0.11). The current role predicts 66.3\% of top roles next season, versus 66.6\% to 68.9\% for the three projections. For the last season, it predicts 60.5\% versus 49.0\% to 58.9\% (Table~\ref{tab:backtest}).

\begin{table}[tbp]
\centering
\caption{Projections of young players' later roles. Projections of a young player's later role, made with the veterans' seasons up to his own season and scored against his posterior role probabilities in the next season (380 player-seasons of 227 players, 2021--22 to 2024--25) and in his last observed season at least two seasons later (253 of 155): gain in expected log score over his current role probabilities (paired standard error) and share of top roles predicted.}\label{tab:backtest}
\small
\begin{tabular}{@{}lcccc@{}}
\toprule
& \multicolumn{2}{c}{Next season} & \multicolumn{2}{c}{Last observed season}\\
\cmidrule(lr){2-3}\cmidrule(l){4-5}
Projection & Gain (SE) & Top role & Gain (SE) & Top role\\
\midrule
\csname @@input\endcsname figures/backtest_rows.tex
\bottomrule
\end{tabular}
\end{table}

\FloatBarrier

%% file: sections/F_playmakers.tex
\section{The Pass-First Question in More Detail}\label{app:playmakers}

\begin{figure}[tbp]
\centering
\includegraphics{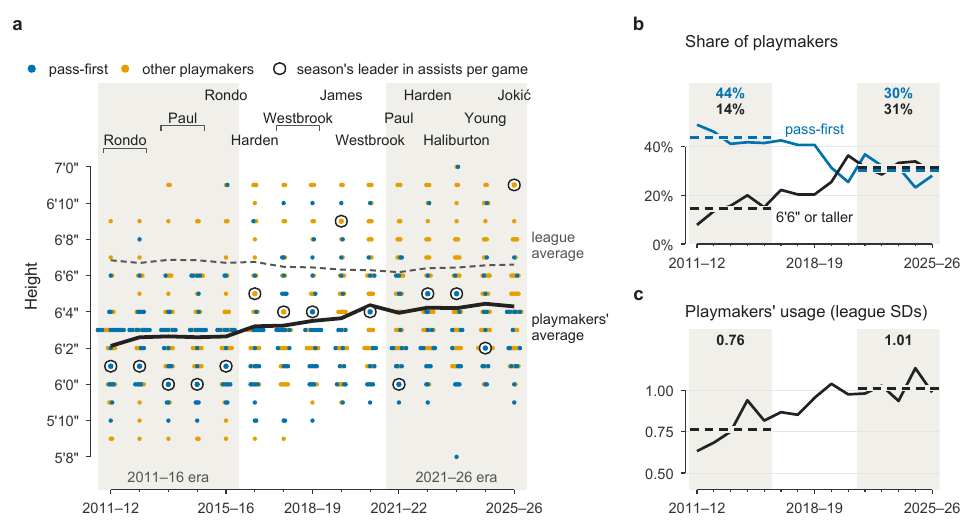}
\caption{Fifteen seasons of playmakers. (a) Every playmaker of each season (top 15\% of rotation players by assist rate) by height, blue if pass-first (at least 0.45 assists per point) and orange otherwise; the ring marks the season's leader in assists per game among all rotation players, named above (bracketed names led in consecutive seasons). Lines: average height of the playmakers (solid) and of the league (dashed). (b) Shares of playmakers who are pass-first and who are 6\,ft 6\,in or taller. (c) Playmakers' average usage in league standard deviations. In (b) and (c), solid lines give each season and dashed lines the averages over the two shaded eras compared in Section~\ref{sec:playmakers}, printed above them. The figure uses no model.}\label{fig:playmakers}
\end{figure}

\paragraph{Fifteen seasons of playmakers.} Figure~\ref{fig:playmakers} tracks the league's playmakers over fifteen
seasons: they grew taller relative to the league, used more of their teams' plays and were less often pass-first.
Each season's playmakers are its
top 15\% of rotation players by assist rate (51 to 57 players). From 2011--16 to 2021--26, their height gap to the
league average halved, from $-4.3$ to $-2.2$\,in, while the league average stayed flat (78.8 and 78.4\,in). The share listed at 6\,ft 6\,in or
taller rose from 14\% to 31\%. Their average usage climbed from 0.76 to 1.01 league standard deviations above the mean,
and their pass-first share fell from 44\% to 30\%. Across all rotation players, pass-first seasons dropped from 9.8\%
to 7.8\% of player-seasons. They fell from 8.2\% to 5.0\% among young players (aged 24 or younger) but rose from
16.2\% to 19.3\% among the oldest (aged 33 or older). Ages are as Basketball-Reference reports them, on February 1 of
the season.

\paragraph{Today's pass-first seasons.} Under our model (Section~\ref{sec:playmakers}), connectors hold 79\% of the
144 pass-first seasons in 2021--26, perimeter scorers hold 17\% and the big roles take the rest. Thresholds of 0.40
and 0.50 assists per point, instead of 0.45, yield connectors' shares of 70\% and 84\%. Posterior mean memberships,
rather than the most likely role, give 76\%. Pass-first seasons score little by definition, so their place in a
low-usage role is expected. What the model adds is who shares that role with them. Chris Paul, Tyus Jones,
T.J.\ McConnell, Kyle Lowry and Tre Jones are connectors in every season, as is Mike Conley from 2022--23. Alongside
them are passing forwards and centers such as Draymond Green and Al Horford. Tyrese Haliburton is a perimeter scorer
in his two seasons of highest usage (24\% and 25\%) and a connector otherwise.

\paragraph{The two-era model.} To compare eras, the model of Section~\ref{sec:playmakers} adds an era indicator $c_i$:
$-\tfrac12$ for 2011--16 and $+\tfrac12$ for 2021--26. The indicator enters both sets of weights, through
$\tilde\zb_i=(1,\zb_i^\top,c_i)^\top$ in \eqref{eq:branch-weights} and $\tilde\xb_i=(1,\xb_i^\top,c_i)^\top$ in
\eqref{eq:role-weights}, and shifts the role means through a coefficient shared within each branch,
\[
\boldsymbol\eta_{i\ell}=\bmu_\ell+\bLambda_m^\top\zb_i+\boldsymbol\Gamma_m^\top\xb_i+c_i\,\boldsymbol\delta_m,
\qquad \boldsymbol\delta_m\in\RR^d,
\]
where $\xb_i$ omits the contract-year indicator. Across both eras, each role retains one mean vector $\bmu_\ell$ and
one set of spreads $\bsigma_\ell$, and each branch retains one correlation matrix $\Rb_m$. Statistics are standardized
on the pooled seasons, while covariates use the standardization of the fifteen-season panel. The fit keeps the paper's
organization: two roles in the guard branch, one in the wing branch and three in the big branch. We select the best
regrouping restart with this organization, 38.4 units of log posterior density below the best overall (one guard role
and three wing roles). All four chains converge (log-posterior split $\hat R$ of 1.002, effective sample size 1,394,
no divergent transitions and none at the maximum tree depth).

\paragraph{One set of roles for both eras.} Table~\ref{tab:eras} gives the shares by role in each era. In the guard
branch, playmaking guards average 6\,ft 3.9\,in and 5.5 assists per 36 minutes. They are pass-first in 45\% of their
seasons and use 17.4\% of their team's plays, versus 22.8\% for scoring guards. Star creators average 6\,ft 10.0\,in
and start 96\% of their games. They use 30.3\% of plays, scoring 26.8 points and giving 6.0 assists per 36 minutes.
Kevin Durant and LeBron James hold this role in every 2011--16 season, joined by Kevin Love in 2013--14. In 2021--26,
Durant, James, Joki\'c, Antetokounmpo, Don\v{c}i\'c, Embiid, Sabonis and Wembanyama hold it in every season they
played. The wing role (16.8\% usage, 6\,ft 7.0\,in) takes 46\% of its shots from three. The two big roles (20.8\% and
14.8\% usage) take 8\% and 2\%.

\begin{table}[tbp]
\centering
\caption{One set of roles for both eras. The paper's model with era terms in the weights and the margins, fitted to 2011--16 and 2021--26 together in the paper's organization of the roles. Shares of each era's player-seasons, of the places among each season's ten leaders in assists per game and of the pass-first seasons (at least 0.45 assists per point), and the share of the variance of height between the most likely branches; shares of player-seasons from the posterior mean memberships and the other shares by the most likely role under them, with 95\% intervals over posterior draws.}\label{tab:eras}
\small
\begin{tabular}{lrr}
\toprule
 & 2011--16 & 2021--26\\
\midrule
\csname @@input\endcsname figures/eras_rows.tex
\bottomrule
\end{tabular}
\end{table}

\paragraph{Two moves among the assist leaders.} The two moves among the assist leaders have different sources. The
star creators rose because their role grew from 11 to 58 most likely seasons, while the share of the role's seasons
among the leaders changed little (18\% and 22\%). Playmaking guards kept roughly their size (176 and 149 most likely
seasons), while fewer of their seasons ranked among the leaders (11\%, then 5\%). Simple tabulations show the same
broad shift without a model. Among the assist leaders, the share with at least 25\% usage rose from 42\% to 70\%, and
the share listed at 6\,ft 8\,in or taller climbed from 4\% to 28\%. In contrast, 70\% and 83\% of the pass-first
seasons had usage below 20\%. The model places these shifts in roles defined on size- and career-adjusted statistics,
separating role growth from changes in what role members do. Height also separates the branches less sharply today:
the share of height variance between the most likely branches falls from 61\% to 48\%. Basketball-Reference lists one
height per player, and barefoot measurements became mandatory only in 2019 \citep{li2019nba}. Players who retired
before 2019--20 keep shoe-on listings, about an inch taller, which may account for part of this fall.

\FloatBarrier

%% file: sections/I_career.tex
\section{Size and Career Stage in the Fitted Model}\label{app:career}

\begin{figure}[tbp]
\centering
\includegraphics{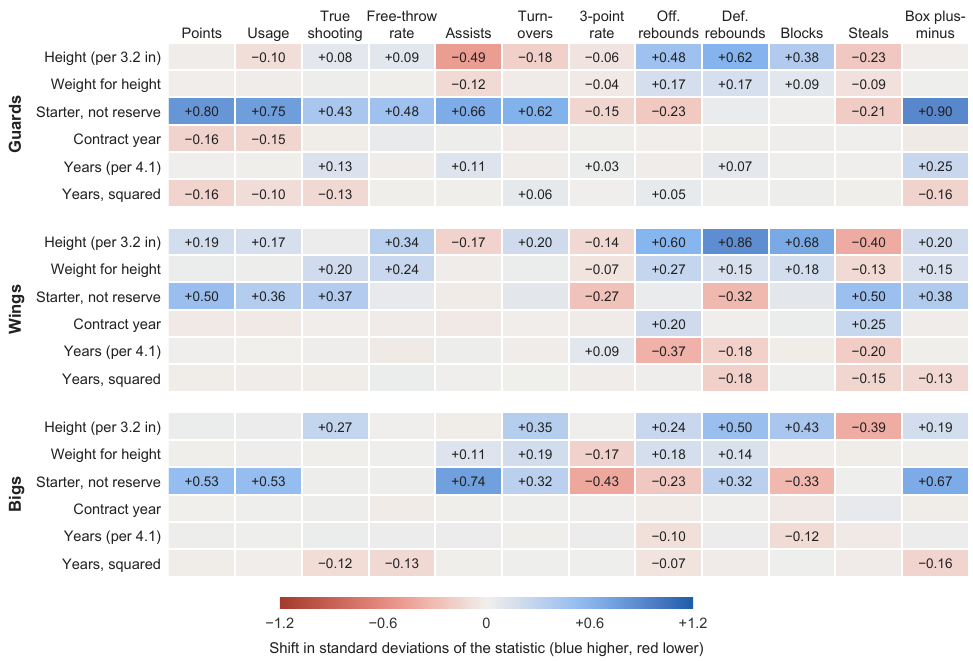}
\caption{Shifts of the statistics within each branch. Posterior mean shift of each transformed, standardized statistic (columns) within the roles of a branch, in standard deviations of the statistic: per 3.2\,in of height, per standard deviation of weight for height, from never to always starting, into a contract year, per 4.1 seasons in the league (one standard deviation) and per standard deviation of the orthogonal square of years. Values are printed where the 95\% interval excludes zero, and the other cells are faded toward grey; blue is higher and red lower.}\label{fig:shifts}
\end{figure}

Table~\ref{tab:weights} reports the branch and role weight coefficients, and Table~\ref{tab:changes} gives the average
change in role probabilities for each career contrast across players in a branch. Figure~\ref{fig:shifts} shows how the
statistics shift within each branch. All three describe associations across player-seasons, not effects.

\begin{table}[tbp]
\centering
\caption{Coefficients of the branch and role weights. Log-odds of each branch or role against the reference named after ``vs'' (posterior mean, 95\% interval and the posterior probability of the sign). Height and weight for height per standard deviation (height 3.2\,in); starter share per unit, from never to always starting; contract year as an indicator; years in the league per standard deviation (4.1 seasons), with an orthogonal square. The wing branch has a single role.}\label{tab:weights}
\small
\begin{tabular}{llrrr}
\toprule
Weights & Covariate & Mean & 95\% interval & P(sign)\\
\midrule
\csname @@input\endcsname figures/weights_rows.tex
\bottomrule
\end{tabular}
\end{table}

\paragraph{Size and the branches.} Height separates the three branches. One standard deviation of height multiplies the
odds of the big over the guard branch by $e^{3.13}=23$ and those of the wing branch by $e^{1.12}=3.1$. Averaged across
players, it goes with a guard-branch probability 26.5 percentage points lower and a big-branch probability 28.0 points
higher, leaving the wings nearly unchanged ($-1.5$). Weight for height adds 5.2 points per standard deviation to the big branch.

\paragraph{Starting and experience.} Within the two multi-role branches, starting goes with the higher-usage role.
Among guards, a full-time starter is 28.0 percentage points [14.3, 41.2] more likely than a reserve to be a perimeter
scorer. Among bigs, a starter is 26.7 points [17.6, 35.4] more likely to be a star creator, mostly at the expense of
skilled bigs ($-24.9$). Experience also goes with the star role among bigs. From the fifth to the twelfth season,
star-creator probability rises by 15.7 points [8.5, 24.2], again at the expense of skilled bigs ($-15.4$). Averaged
across bigs, that probability is 9.5\% in a rookie season, 10.7\% in the fifth and 26.4\% in the twelfth. By contrast,
experience moves the split between the two guard roles by less than six points.

\begin{table}[tbp]
\centering
\caption{Average changes of the role probabilities. Average change of the role probabilities within a branch, in percentage points (95\% intervals), when one covariate changes and the others keep their observed values; players weighted by their posterior membership in the branch.}\label{tab:changes}
\small
\setlength{\tabcolsep}{3pt}
\resizebox{\textwidth}{!}{%
\begin{tabular}{llrrrr}
\toprule
Branch & Role & Contract year & Starter, not reserve & 1st to 5th season & 5th to 12th season\\
\midrule
\csname @@input\endcsname figures/changes_rows.tex
\bottomrule
\end{tabular}}
\end{table}

\paragraph{Contract years.} A contract year goes with a lower star-creator probability among bigs, by 9.9 percentage
points [2.0, 16.2], while among guards the interval of the shift includes zero. The shift among bigs rests on few seasons: contract
years make up 7.6\% of star creators' membership-weighted seasons, against 22.5\% to 34.9\% in the other roles. They
account for 4 of the 53 most likely star-creator seasons. Within a branch, contract years also shift few statistics:
the 95\% interval excludes zero for 4 of the 36 shifts (Figure~\ref{fig:shifts}).

\paragraph{Shifts of the statistics.} Within each branch, size and career stage shift expected statistics through the
coefficient matrices $\bLambda_m$ and $\boldsymbol\Gamma_m$ of \eqref{eq:role-moments} (Figure~\ref{fig:shifts}). In
every branch, taller players rebound and block more and steal less. A full-time starter scores 0.50 to 0.80 standard
deviations more per minute than a reserve in the same branch. Starters also have higher BPM (0.38 to 0.90) and usage
(0.36 to 0.75). Starting guards pass more and shoot better, while starting bigs pass more and take fewer threes. Each
standard deviation of experience goes with 0.25 standard deviations more BPM among guards, through passing and true
shooting. The negative square of experience bends every branch's BPM back down late in a career.

\FloatBarrier